\documentclass[11pt,letterpaper]{article}
\usepackage[margin=1in]{geometry}
\usepackage[T1]{fontenc}
\usepackage[utf8]{inputenc}
\usepackage{lmodern}
\usepackage{microtype}
\usepackage{amsmath,amssymb}
\usepackage{graphicx}
\usepackage{booktabs}
\usepackage{array} 
\usepackage{siunitx}
\usepackage{tikz}
\usetikzlibrary{arrows.meta,positioning}
\usepackage{placeins}
\usepackage[numbers,sort&compress]{natbib}
\usepackage[hidelinks]{hyperref}
\graphicspath{{figures/}}
\DeclareSIUnit[number-unit-product = {}]{\percent}{\%}
\newcommand{\ow}{OpenWAAM}
\newcommand{\code}[1]{\texttt{#1}}
\providecommand{\siref}{}
\DeclareRobustCommand{\siref}[1]{\ifcsname siref@#1\endcsname\csname siref@#1\endcsname\else ??\fi}
\expandafter\def\csname siref@fig:bracket\endcsname{S15}
\expandafter\def\csname siref@fig:cost\endcsname{S17}
\expandafter\def\csname siref@fig:four\endcsname{S12}
\expandafter\def\csname siref@fig:in718compare\endcsname{S11}
\expandafter\def\csname siref@fig:in718maps\endcsname{S9}
\expandafter\def\csname siref@fig:robot\endcsname{S21}
\expandafter\def\csname siref@fig:si-arc\endcsname{S18}
\expandafter\def\csname siref@fig:si-holscher-arc\endcsname{S20}
\expandafter\def\csname siref@fig:si-pioneer-dm\endcsname{S22}
\expandafter\def\csname siref@fig:si-ushio\endcsname{S19}
\expandafter\def\csname siref@fig:slices\endcsname{S5}
\expandafter\def\csname siref@fig:sweep\endcsname{S13}
\expandafter\def\csname siref@fig:tuning\endcsname{S6}
\expandafter\def\csname siref@sec:demo-bracket\endcsname{S10.4}
\expandafter\def\csname siref@sec:demo-cost\endcsname{S10.5}
\expandafter\def\csname siref@sec:demo-four\endcsname{S10.2}
\expandafter\def\csname siref@sec:demo-sweep\endcsname{S10.3}
\expandafter\def\csname siref@sec:demo-tune\endcsname{S10.1}
\expandafter\def\csname siref@si:cases\endcsname{S9}
\expandafter\def\csname siref@si:defects\endcsname{S6}
\expandafter\def\csname siref@si:drive\endcsname{S4.6}
\expandafter\def\csname siref@si:geometry\endcsname{S5}
\expandafter\def\csname siref@si:history\endcsname{S2.8}
\expandafter\def\csname siref@si:ism\endcsname{S3}
\expandafter\def\csname siref@si:learned\endcsname{S5.4}
\expandafter\def\csname siref@si:materials\endcsname{S7}
\expandafter\def\csname siref@si:meltpool\endcsname{S1}
\expandafter\def\csname siref@si:partscale\endcsname{S2}
\expandafter\def\csname siref@si:record\endcsname{S6.3}
\expandafter\def\csname siref@si:recycle\endcsname{S1.9}
\expandafter\def\csname siref@si:results\endcsname{S10}
\expandafter\def\csname siref@si:robot\endcsname{S4}
\expandafter\def\csname siref@si:transfer\endcsname{S1.8}
\expandafter\def\csname siref@si:use\endcsname{S11}
\expandafter\def\csname siref@si:val-arc\endcsname{S12.3}
\expandafter\def\csname siref@si:val-beads\endcsname{S12.2}
\expandafter\def\csname siref@si:val-block\endcsname{S12.5}
\expandafter\def\csname siref@si:val-pioneer\endcsname{S12.6}
\expandafter\def\csname siref@si:val-robot\endcsname{S12.4}
\expandafter\def\csname siref@si:val-wall\endcsname{S12.1}
\expandafter\def\csname siref@si:validation\endcsname{S12}
\expandafter\def\csname siref@si:verification\endcsname{S8}
\expandafter\def\csname siref@si:versions\endcsname{S13}
\expandafter\def\csname siref@tab:alloys\endcsname{S10}
\expandafter\def\csname siref@tab:arcconst\endcsname{S21}
\expandafter\def\csname siref@tab:beadvar\endcsname{S20}
\expandafter\def\csname siref@tab:bracket\endcsname{S17}
\expandafter\def\csname siref@tab:cost\endcsname{S18}
\expandafter\def\csname siref@tab:coupling\endcsname{S4}
\expandafter\def\csname siref@tab:criteria\endcsname{S5}
\expandafter\def\csname siref@tab:dingbow\endcsname{S19}
\expandafter\def\csname siref@tab:drive\endcsname{S3}
\expandafter\def\csname siref@tab:fourbuilds\endcsname{S15}
\expandafter\def\csname siref@tab:fourrecon\endcsname{S14}
\expandafter\def\csname siref@tab:generic\endcsname{S13}
\expandafter\def\csname siref@tab:imp3\endcsname{S12}
\expandafter\def\csname siref@tab:materials\endcsname{S6}
\expandafter\def\csname siref@tab:mpcfg\endcsname{S1}
\expandafter\def\csname siref@tab:process\endcsname{S9}
\expandafter\def\csname siref@tab:robot\endcsname{S22}
\expandafter\def\csname siref@tab:si-pioneer-probe\endcsname{S24}
\expandafter\def\csname siref@tab:si-pioneer-sweep\endcsname{S23}
\expandafter\def\csname siref@tab:si-pioneer-timing\endcsname{S25}
\expandafter\def\csname siref@tab:sweep\endcsname{S16}
\expandafter\def\csname siref@tab:tests\endcsname{S8}
\expandafter\def\csname siref@tab:thcfg\endcsname{S2}
\expandafter\def\csname siref@tab:tunelog\endcsname{S11}
\expandafter\def\csname siref@tab:veriffull\endcsname{S7}

\begin{document}
\begin{center}
{\LARGE OpenWAAM: an Open-Source Framework Linking Melt-Pool Physics,\\[3pt] Part-Scale Thermal History and Robot Motion\\[3pt] for Wire Arc Additive Manufacturing\par}
\vspace{1.4em}
{\large Achuth Chandrasekhar$^{1}$\qquad Amir Barati Farimani$^{1,2,3,4,*}$\par}
\vspace{1.1em}
{\small
$^{1}$Department of Mechanical Engineering\\
$^{2}$Department of Chemical Engineering\\
$^{3}$Department of Materials Science and Engineering\\
$^{4}$Machine Learning Department\\
Carnegie Mellon University, 5000 Forbes Avenue, Pittsburgh, PA 15213, USA\\[4pt]
$^{*}$Corresponding author: barati@cmu.edu\par}
\end{center}
\vspace{1.2em}

\begin{center}\textbf{Abstract}\end{center}
\begin{quote}\small
Wire arc additive manufacturing (WAAM) couples three problems usually simulated in separate tools: the melt pool of one bead, the thermal history of the part, and the motion of the robot carrying the torch. We present \ow, an open-source Python framework in which a free-surface melt-pool solver, a part-scale thermal and inherent-strain model, and a robot planner with flexible-joint dynamics share one description of process, material, toolpath and time. The numerical methods are verified against analytic solutions, and the models compared with measurements from eight published studies. With inputs fixed before the data were examined, first-layer peak plate temperatures of a four-layer steel wall were within \SI{14}{\kelvin} at four thermocouples. A wire-melting relation predicted the mean arc current along a held-out torch-height ramp with a mean absolute error of \SI{5.9}{\ampere}, but underestimated the response to fast height changes by an order of magnitude. On thirty-two-layer walls, heat loss to the fixture changed the mean plate-temperature error by \SI{57}{\kelvin}, while replaying recorded robot timing changed it by \SI{2}{\kelvin} or less; both figures rest on one thermocouple of uncertain position. The defect indicators did not identify the two walls rejected for porosity on radiographs, and only the magnitude of distortion was matched, after calibration on each geometry. An impeller simulated in three alloys shows how one toolpath leads to different interpass waits. \ow{} is suited to comparative studies of process timing and thermal history in steel; predicting defects and distortion in complex parts needs further validation.
\end{quote}

\noindent\textbf{Keywords:} wire arc additive manufacturing; directed energy deposition; multi-scale simulation; error budget; open-source software; robot path planning; thermal history.
\vspace{0.6em}

\section{Introduction}
Wire arc additive manufacturing builds large metal parts by depositing weld beads with an arc torch carried by a robot or gantry \cite{williams2016,ding2015review,rodrigues2019}; this paper concerns WAAM with gas metal arc welding (GMAW). Deposition rates of kilograms per hour and low equipment cost make it attractive for titanium, nickel, steel and aluminum components a meter or more across. These same features make the process hard to control. Each bead is a moving pool of liquid metal several millimeters wide whose shape depends on arc forces and wetting. The part accumulates heat over hours, so layer 40 is deposited under different conditions from layer 2, and porosity, lack of fusion, coarse or segregated microstructure, residual stress and distortion all follow from that thermal history \cite{wu2018,debroy2018,denlinger2015}. The torch path, in turn, is constrained by the reach, joint limits and joint speeds of the six-axis arm that carries it.

Simulation of the process has developed along three largely separate lines \cite{chen2025review}. Melt-pool models resolve the free surface, fluid flow and heat transfer of one or a few beads and predict bead shape, penetration and cooling rate \cite{ou2018,ou2021,cadiou2020}. Part-scale models omit the fluid flow, activate elements as material is deposited, and compute temperature, stress and distortion of the whole build \cite{ding2011,michaleris2014}; inherent-strain methods reduce the mechanical cost further \cite{liang2018}. Path-planning and robotics work treats the bead as a geometric primitive and addresses slicing, bead overlap, thin walls and the automation of the cell \cite{ding2015bead,ding2015path,ding2016mat,ding2016cad,michel2019,xia2020}.

The software follows the same division. Free-surface simulations of WAAM are mostly run in commercial computational fluid dynamics codes. Part-scale thermo-mechanical analyses are run in commercial finite-element or welding-simulation packages \cite{montevecchi2018,graf2018,abusalma2022,schonegger2024}, with user subroutines for the heat source and for element activation. Digital-twin frameworks for WAAM and metal additive manufacturing connect sensing, control and process models of the cell, usually through reduced or surrogate models \cite{mu2023,gunasegaram2021}. Tannous et al.\ \cite{tannous2026} calibrated an OpenFOAM thermal simulation of the open PIONEER walls, which we also use, with a machine-learned reduced-order model. To our knowledge, none of the tools above drives the thermal model with the timed motion of the robot or couples the arm to the melt pool. Open-source continuum codes for additive manufacturing exist, for example AdditiveFOAM \cite{coleman2025} and laserbeamFoam \cite{flint2023}, but they target beam processes and powder beds and contain no model of the machine. Open robot-side software for WAAM, such as the multi-robot architecture of He et al.\ \cite{he2025}, addresses motion, sensing and control rather than the physics of the deposit. Questions that cross these boundaries are therefore hard to answer: how much the arm's tracking error changes the bead, what a slow-down at a corner does to the temperature of the next layer, or which process settings the hub and the blades of an impeller should receive. At present, answering them requires moving data by hand between tools with different geometry descriptions and time bases.

\ow{} places the melt pool, the part and the robot in one code base with one description of the process, the material, the toolpath and time. The part-scale thermal model reads the timed robot trajectory rather than a nominal path, the arm and the melt pool can be advanced together in a two-way co-simulation, and the source code and tests of every model are public. The contributions of this paper are:
\begin{enumerate}
\item the coupling of a free-surface melt-pool solver, a part-scale thermal and inherent-strain model, and a robot planner with flexible-joint arm dynamics, which exchange bead shape, timed trajectory and arc state through defined interfaces (Sections~\ref{sec:overview}--\ref{sec:defects});
\item a verification suite, and a validation table that sorts fifteen comparisons (with eight published studies and with a manufacturer's specification and manual) by how each was tested (Sections~\ref{sec:verification} and~\ref{sec:validation});
\item a part-scale demonstration on an impeller simulated in three alloys on one toolpath (Section~\ref{sec:demos}).
\end{enumerate}

We use \ow{} to ask which inputs control the error of a coupled WAAM simulation. On steel walls with recorded robot motion, arc signals and plate temperatures, we compare nominal and recorded torch timing under one thermal model and set the effect against those of arc efficiency and heat loss to the fixture. We report in one table which predictions passed a test made before the data were seen, which needed calibration, and which failed. An impeller simulated in three alloys shows how one toolpath yields different interpass waits in a more complex part. Equations, discretization details, parameter tables, further demonstrations and the complete result tables are in the Supporting Information (SI).

\section{Software overview}\label{sec:overview}
\ow{} is a Python package (MIT license) of about 8600 lines. Array operations use NumPy and SciPy \cite{harris2020,virtanen2020}, and the inner loops of the flow solver, the thermal model and the mesh voxelizer are compiled with Numba \cite{lam2015}. Optional extras add PyBullet \cite{pybullet} for rigid-body robot dynamics and scikit-image \cite{vanderwalt2014} for silhouettes and meshing. A separate, experimental subpackage (\code{openwaam.ml}) that estimates single-bead width and height from published measurements is not loaded by the simulation and is not used in this paper. Cases are defined in YAML files and can be run from the command line or from Python; 150 automated tests run in continuous integration (Table~\siref{tab:tests}).

\begin{figure}[htbp]
\centering
\resizebox{\textwidth}{!}{
\begin{tikzpicture}[font=\footnotesize, every node/.append style={execute at begin node={\hyphenpenalty=10000 \exhyphenpenalty=10000 }}, >=Latex,
  box/.style={draw, rounded corners=2pt, align=center, minimum height=9mm, inner sep=3pt, fill=#1},
  box/.default={white}, lab/.style={font=\scriptsize\itshape, align=center, text=black!70},
  arr/.style={->, line width=0.5pt}, tw/.style={<->, line width=0.5pt}]
\definecolor{cin}{RGB}{232,238,247}\definecolor{cgeo}{RGB}{235,244,232}\definecolor{crob}{RGB}{252,240,225}
\definecolor{cphy}{RGB}{250,230,226}\definecolor{cana}{RGB}{240,233,247}
\node[box=cin, text width=27mm] (img) at (0,0) {Images\\ \texttt{vision}};
\node[box=cin, text width=27mm] (lrn) at (3.3,0) {Learned image-to-3-D, mesh, STL\\ \texttt{reconstruct}};
\node[box=cin, text width=27mm] (par) at (6.6,0) {Parametric part\\ \texttt{parts}};
\node[box=cin, text width=27mm] (pro) at (10.6,0) {Process and alloy\\ \texttt{process}, \texttt{materials}};
\node[box=cgeo, text width=60mm] (sol) at (3.3,-1.9) {Voxel solid: scale, build direction, overhang and thin-wall checks\\ \texttt{solids}};
\node[box=cphy, text width=27mm] (mp) at (10.6,-1.9) {Melt-pool solver\\ \texttt{meltpool}};
\node[box=cgeo, text width=27mm] (pln) at (1.65,-3.9) {Layer planner: rings and single beads};
\node[box=crob, text width=27mm] (bead) at (6.6,-3.9) {Bead model: width, layer height, step-over};
\node[box=crob, text width=27mm] (dyn) at (10.6,-3.9) {Arm dynamics, PyBullet\\ \texttt{robot.bullet}, \texttt{cosim}};
\node[box=crob, text width=60mm] (rob) at (3.3,-5.9) {Robot plan: timing, inverse kinematics, reach and speed checks, RAPID / G-code\\ \texttt{robot}, \texttt{workflow}};
\node[box=cphy, text width=60mm] (th) at (3.3,-7.9) {Part-scale thermal model with element birth and interpass control\\ \texttt{partscale}};
\node[box=cphy, text width=27mm] (ism) at (10.6,-7.9) {Distortion: layer-wise inherent strain};
\node[box=cana, text width=27mm] (map) at (1.65,-9.9) {Thermal-history maps on sections};
\node[box=cana, text width=27mm] (def) at (4.95,-9.9) {Defect indicators\\ \texttt{defects}};
\node[box=cana, text width=27mm] (tun) at (10.6,-9.9) {Parameter search\\ \texttt{tune}};
\draw[arr] (img) -- (img |- sol.north);
\draw[arr] (lrn) -- (sol);
\draw[arr] (par) -- (par |- sol.north);
\draw[arr] (sol.south -| pln) -- (pln);
\draw[arr] (pro) -- (mp);
\draw[arr] (mp.south west) -- node[lab, above, sloped]{bead section} (bead.north east);
\draw[arr] (bead) -- (pln);
\draw[tw] (mp) -- node[lab, right]{two-way,\\ every fluid step} (dyn);
\draw[arr] (pln) -- (pln |- rob.north);
\draw[arr] ([yshift=2.5mm]rob.east) -| node[lab, pos=0.25, above]{joint trajectory} (dyn.south);
\draw[arr] (rob) -- node[lab, right]{torch position, arc state, arc power} (th);
\draw[arr] (th) -- (ism);
\draw[arr] (th.south -| map) -- (map);
\draw[arr] (map) -- (def);
\draw[arr] (def) -- node[lab, above]{score} (tun);
\draw[arr] (tun.east) -- ++(0.7,0) |- node[lab, pos=0.25, right]{power per\\ feature,\\ interpass\\ temperature} ([yshift=-2.5mm]rob.east);
\end{tikzpicture}}
\caption{Structure of \ow. Geometry becomes a voxel solid, which is checked and sliced into beads. The robot plan turns beads into a timed joint trajectory. The part-scale thermal model follows that trajectory; its history fields feed the screening indicators, which a parameter search uses to change arc power per feature and the interpass temperature. The melt-pool solver supplies the bead section and is coupled to the arm dynamics in a two-way co-simulation. Module names are set in typewriter face. The learned image-to-3-D route drawn in the top row is an interface that has not been run against a live model (Section~\siref{si:learned}).}
\label{fig:arch}
\end{figure}
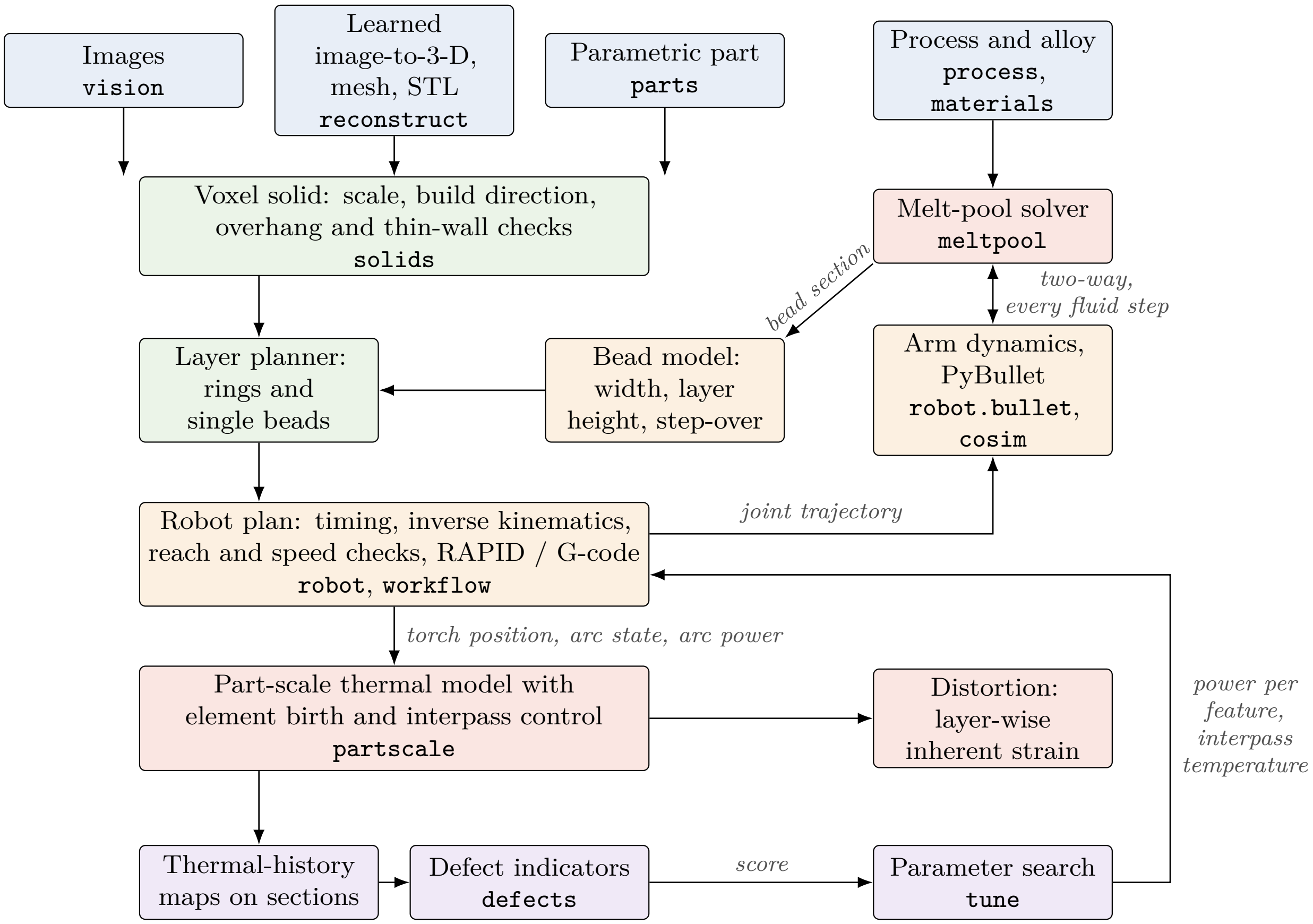

Figure~\ref{fig:arch} shows how the modules connect, and Table~\ref{tab:scales} lists their scales and what passes between them. Four objects carry this information. A \code{Process} holds current, voltage, arc efficiency, wire diameter, wire feed speed and travel speed, and derives arc power, heat input and bead area. A \code{Material} holds constant thermophysical and elastic properties for one of five alloys (ER70S-6, 316L, Inconel 718, Ti-6Al-4V and Al-5356; Table~\siref{tab:materials}). A \code{Toolpath} is an ordered list of welding and travel segments, each tagged with its layer, a feature label and an arc-power multiplier. A \code{Trajectory} is the toolpath sampled in time: position, arc state and power multiplier at each instant, after acceleration limits, corner slow-downs, dwells and any re-timing forced by joint-speed limits. Because the thermal model reads the trajectory and not the nominal path, any re-timing in the robot plan reaches the temperature field. The symbols used in the main text are listed in Table~\ref{tab:nomenclature}.

\begin{table}[htbp]
\centering\small
\caption{The models in \ow{} and the quantities that pass between them. Computing times are for the examples in Section~\ref{sec:demos} on two CPU cores.}
\label{tab:scales}
\begin{tabular}{>{\raggedright\arraybackslash}p{1.9cm}>{\raggedright\arraybackslash}p{3.4cm}>{\raggedright\arraybackslash}p{3.3cm}>{\raggedright\arraybackslash}p{5.9cm}}
\toprule
Model & Resolves & Typical size and cost & Passes on (quantity, unit, rate) \\
\midrule
Melt pool & free surface, flow, melting and freezing of one bead & $26\times6\times9$ mm, 0.3--0.4 mm cells; about 10 min for \SI{1.5}{\second} & to the bead model: bead width and height (mm), once per process setting; to the arm loop: height of the pool surface under the wire (m), every fluid step (about \SI{0.1}{\milli\second}) \\
Part & temperature history of every voxel; distortion and residual stress & 100--400 mm, 1--4 mm voxels; half a minute for a ten-layer wall, 20 min for the impeller & to the indicators and the search: history fields per voxel (K, s, \si{\kelvin\per\second}), once per run; to the plan and programs: wait before each layer (s) \\
Robot planner & bead spacing, toolpath, joint motion & seconds & to the part model: trajectory (position in m, arc state, power multiplier), every 1--\SI{2}{\milli\metre} of path; controller programs \\
Arm dynamics & executed tool-tip motion of a flexible-joint arm & minutes & to the melt pool: tool-tip position (m) and arc current (A), every fluid step; arm step \SI{0.5}{\milli\second}; height correction at \SI{50}{\hertz} \\
\bottomrule
\end{tabular}
\end{table}

\begin{table}[htbp]
\centering\small
\caption{Nomenclature for the main text. Symbols used only in the SI are defined there.}
\label{tab:nomenclature}
\begin{tabular}{>{\raggedright\arraybackslash}p{2.2cm}>{\raggedright\arraybackslash}p{5.2cm}>{\raggedright\arraybackslash}p{2.2cm}>{\raggedright\arraybackslash}p{5.2cm}}
\toprule
Symbol & Meaning & Symbol & Meaning \\
\midrule
$\alpha$ & metal volume fraction & $I$, $V$ & arc current (A), voltage (V) \\
$\mathbf{u}$, $\mathbf{u}^*$, $p$ & velocity, velocity before projection, pressure & $\eta$ & arc efficiency \\
$\rho$, $\rho_m$, $\rho_g$ & density: mixture, metal, gas & $d_w$, $v_w$, $v_t$ & wire diameter, wire feed and travel speed \\
$\mu$, $\beta$, $\mathbf{g}$ & viscosity, volumetric expansion coefficient, gravity & $a$, $b$ & wire-melting constants in $v_w=aI+bLI^2$ \\
$T$, $T_s$, $T_l$ & temperature, solidus, liquidus & $L$ & electrode extension (m) \\
$A$, $C$ & mushy-zone drag and its constant & $\ell_\mathrm{arc}$; $L_a$ & arc length (melting relation; dynamic arc) \\
$S$, $S_c$ & solid fraction; fraction at which flow stops & CTWD & contact-tip-to-work distance \\
$\mathbf{f}_\sigma$, $\mathbf{f}_M$ & surface-tension and Marangoni forces & $L_\mathrm{c}$ & inductance of the welding circuit \\
$\mathbf{f}_\mathrm{arc}$, $\mathbf{f}_L$ & arc-pressure and Lorentz forces & $U_s$, $K_s$ & source voltage and slope \\
$t$, $\Delta t$ & time, time step & $R_c$, $R_e$, $R_a$ & cable, electrode and arc resistance \\
$w$, $s$ & bead width, step-over & $u_{a0}$, $E_a$ & arc voltage offset, arc field strength \\
$T_\mathrm{reheat}$, $T_\mathrm{boil}$ & highest reheat temperature, boiling point & $E$, $\nu$, $\sigma_y$ & Young's modulus, Poisson's ratio, yield stress \\
$h_\mathrm{base}$ & heat-transfer coefficient to the fixture & IoU & intersection over union \\
\bottomrule
\end{tabular}
\end{table}

\section{Models}\label{sec:models}
\subsection{Melt pool}\label{sec:meltpool}
The bead-scale model is a one-fluid volume-of-fluid formulation \cite{hirt1981} on a uniform staggered grid. The volume fraction $\alpha$ of metal, solid or liquid, is advected with the incompressible velocity field $\mathbf{u}$; the rest of each cell is shielding gas. The momentum equation is
\begin{equation}
\rho\left(\frac{\partial\mathbf{u}}{\partial t}+\mathbf{u}\cdot\nabla\mathbf{u}\right)=-\nabla p+\nabla\cdot(\mu\nabla\mathbf{u})+\rho\mathbf{g}-\rho_m\beta(T-T_l)\mathbf{g}\,\alpha-A\,\mathbf{u}+\mathbf{f}_\sigma+\mathbf{f}_M+\mathbf{f}_\mathrm{arc}+\mathbf{f}_L ,
\label{eq:mom}
\end{equation}
with $\rho=\alpha\rho_m+(1-\alpha)\rho_g$. The terms after gravity are buoyancy, a Carman--Kozeny drag $A=C S^2/((1-S)^3+10^{-3})$ in the mushy zone with solid fraction $S$ \cite{voller1987}, surface tension as a continuum surface force \cite{brackbill1992}, the Marangoni stress from the temperature dependence of surface tension, a Gaussian arc pressure, and the Lorentz force from the closed-form solution for a Gaussian current density entering a plate \cite{kou1985,tsao1988}. The pressure projection \cite{chorin1968} solves $\nabla\cdot[(\rho+\Delta t\,A)^{-1}\nabla p]=\nabla\cdot\mathbf{u}^*/\Delta t$ by preconditioned conjugate gradients. With the drag inside the projection coefficient, the pressure cannot drive flow through frozen metal; a drag applied only as an explicit source does not guarantee this.

The interface is advected with the THINC/WLIC scheme \cite{xiao2005,yokoi2007} and the dilatation correction of Weymouth and Yue \cite{weymouth2010}, so that metal volume is conserved to the tolerance of the pressure solve. Surface-tension forces are discretized on cell faces in the same way as the pressure gradient, and curvature comes from height functions \cite{cummins2005} where the stencil contains a single-valued graph of the surface. Energy is carried as a volumetric enthalpy that is advected with the same fluxes as $\alpha$, with latent heat spread linearly between solidus and liquidus and an exact inversion for temperature. The arc delivers a Gaussian heat flux on the pool surface; losses are convection, radiation and Hertz--Knudsen evaporation.

\begin{figure}[htbp]
\centering
\includegraphics[width=0.92\textwidth]{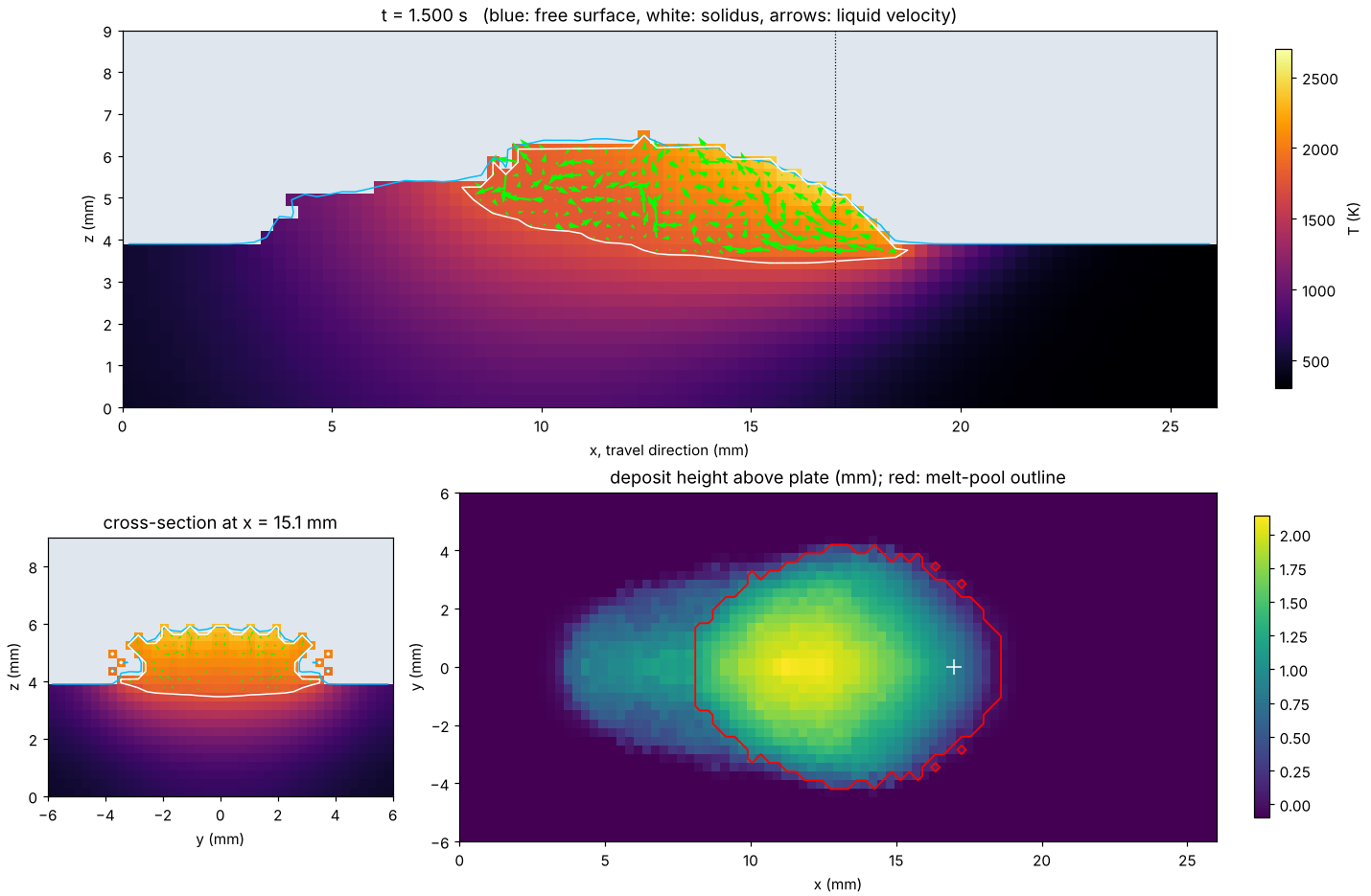}
\caption{Melt-pool solution for one ER70S-6 bead after \SI{1.5}{\second} (164 A, \SI{17.8}{\volt}, wire feed \SI{66.7}{\milli\metre\per\second}, travel \SI{8}{\milli\metre\per\second}, \SI{0.3}{\milli\metre} cells, half domain mirrored). Top: temperature on the symmetry plane with the free surface (blue), the solidus (white) and liquid velocity (arrows); the dotted line is the wire axis. Bottom left: cross-section behind the pool. Bottom right: deposit height above the plate and the pool outline.}
\label{fig:meltpool}
\end{figure}

Metal enters continuously at the wire feed rate on the pool surface under the wire, together with the droplet impact momentum, and the enthalpy of the incoming metal is subtracted from the arc power so that the total equals $\eta V I$. Two modeling choices limit what the solver can be used for. First, the gas has no dynamics of its own: velocity on gas-dominated faces is relaxed to rest, so there is no plasma jet, and penetration is under-predicted. Second, two settings control how far liquid spreads over cold metal before it stops: the contact angle on frozen metal, and the solid fraction $S_c$ at which mushy metal stops flowing. The comparison with measured beads in Section~\ref{sec:val-bead} shows that the second matters far more than the first; its default ($S_c=0.3$) was chosen on one of those beads. Figure~\ref{fig:meltpool} shows a typical solution. Detached fragments of metal smaller than a cell are removed and their volume is fed back under the wire (Section~\siref{si:recycle}). The full set of equations, the time-step limits and all defaults are in Section~\siref{si:meltpool}.

\subsection{Part-scale thermal model and history fields}\label{sec:partscale}
At part scale the flow is omitted and heat conduction is solved in enthalpy form on a voxel grid by an explicit finite-volume scheme. A voxel inside a bead's section is activated, slightly above the liquidus, when the torch passes the nearest point of the path \cite{michaleris2014}. A Goldak double-ellipsoid source \cite{goldak1984} moves with the torch and is renormalized over the active voxels at every step, so the delivered power is exact on any grid and next to free edges. The enthalpy of newly deposited metal is charged against the arc power, and the source carries the remainder; the energy balance (arc energy in equals stored plus lost) closes to $10^{-6}$ in the tests. Exposed faces lose heat by convection and radiation, and the plate conducts to the fixture through a heat-transfer coefficient $h_\mathrm{base}$, referred to below as the fixture coefficient.

Three features support whole-part studies. First, interpass-temperature control: before each layer the simulated torch waits until the point where the arc will strike has cooled below a set temperature, as an operator with a pyrometer would; the waits are recorded and shift the clock. Second, each trajectory sample carries an arc-power multiplier, so different features of a layer can receive different power. Third, the model records for every voxel, as the build proceeds, the quantities from which microstructure and defects are usually argued: peak temperature; time above the liquidus; time above an alloy-specific critical temperature since the last melting; the highest temperature reached after first cooling, which shows whether later beads remelted the voxel; the cooling rate through a window below the solidus; and the time of deposition. These history fields are the input to Section~\ref{sec:defects}.

The model does not resolve the pool, and with the handbook liquid conductivity the pool overheats. An effective liquid conductivity (three times the handbook value in all studies here) stands in for convective mixing; it is an input, not a prediction. There is no evaporative cooling. As a result, peak temperatures inside the pool are not physical: in the impeller of Section~\ref{sec:demo-impeller} they exceed the boiling point of each alloy by 600 to \SI{1250}{\kelvin}. Points in the plate, \SI{5}{\milli\metre} or more from the pool, are not affected in this way (Section~\ref{sec:val-wall}). Every quantity derived from the pool peak, in particular the vaporization indicator and the porosity marks of Section~\ref{sec:defects}, inherits this error.

\subsection{Distortion}\label{sec:distortion}
Distortion and residual stress are estimated by a layer-wise inherent-strain method \cite{liang2018} on a coarsened copy of the voxel grid, with eight-node hexahedra with incompatible modes \cite{taylor1976}. Layers are activated in build order with an initial strain, the structure is re-equilibrated with the plate clamped, and the clamps are finally released. Elements that are deposited before any element connecting them to the part, as at the tip of a thin blade on a coarse grid, are free bodies at that step; they are excluded until they share a face with the clamped body and receive their strain then. The inherent strain is an input. The default, $-(1-\nu)\sigma_y/E$ in-plane, is the shrinkage that leaves a fully restrained layer at yield and is meant to be replaced by a value calibrated on a coupon; with it the model is linear elastic. A second option for straight beads lets the deposit shrink by its thermal contraction along the bead with the von Mises stress capped at yield, and adds the plastic strain of the plate under the bead, computed from the peak temperature that the thermal model gives there. This option was added after the first comparison in Section~\ref{sec:val-wall}.

\subsection{Robot cell}\label{sec:robot}
The robot module starts from a bead model. A parabolic section with the area fixed by mass conservation, $\pi d_w^2 v_w/(4 v_t)$, and a width-to-height ratio that is either assumed or taken from the melt-pool solver gives the bead width $w$; flat multi-bead layers use a center distance of $0.738\,w$ \cite{ding2015bead}. Toolpaths are built for walls, cylinders, raster-filled blocks, slices of an STL file, or the generic planner of Section~\ref{sec:geometry}.

A toolpath is timed with an acceleration-limited speed profile, stops where the arc switches, slow-downs through corners, and dwells. Arms are described by Denavit--Hartenberg parameters or read from a URDF file; an ABB IRB 2600-12/1.65, a UR10e and a generic six-axis arm are included. Inverse kinematics is solved by damped least squares \cite{nakamura1986} on a five-degree-of-freedom task (tip position and wire direction), with the rotation about the wire left free and used to stay away from joint limits. The plan reports reachability, the margin to joint limits, joint speeds against their limits (re-timing the motion where a limit would be exceeded) and manipulability, and is exported as ABB RAPID, G-code and joint-space tables.

\subsection{Arm dynamics and two-way coupling to the melt pool}\label{sec:cosim}
Kinematic planning assumes that the torch is where it was commanded to be. To test that assumption, the planned joint trajectory can be executed in PyBullet \cite{pybullet} on the same URDF that the planner reads (the two agree on tool position to \SI{e-6}{\metre}). Two levels are available. The ideal level uses rigid links and torque-limited joint motors, and adds the deposit to the scene as collision geometry that grows behind the torch, so that the arm is checked against the part as it exists at each moment. The flexible level adds, per joint, a rotor inertia with Coulomb and viscous friction, a gearbox modeled as a torsional spring and damper, and a cascaded position--velocity servo fed back only from the motor encoder, with inverse-dynamics feedforward and deflection compensation. Link inertias are integrated from the link meshes at a uniform density chosen to reproduce the catalog mass of 272 kg. Every drive parameter is an order-of-magnitude estimate (Table~\siref{tab:drive}); the model structure is designed to accept a measured parameter set.

The flexible arm and the melt-pool solver can be advanced together, exchanging data every fluid step (about \SI{0.1}{\milli\second}; the arm steps at \SI{0.5}{\milli\second}):
\begin{itemize}
\item the executed tool-tip position sets where the arc heat, pressure and Lorentz force act in the fluid solver;
\item the height of the pool surface under the wire and the tool-tip height give the contact-tip-to-work distance (CTWD);
\item the CTWD sets the arc current through the self-regulation of a constant-voltage source. The wire melts at the rate $v_w=aI+bLI^2$ \cite{lesnewich1958}, where $L$ is the length of wire between contact tip and arc, so at a fixed wire feed a longer extension draws less current. The current is the root of this relation at $L=\mathrm{CTWD}-\ell_\mathrm{arc}$, scaled to the process current at the set point; for \SI{1.2}{\milli\metre} steel wire the slope is about \SI{-2.5}{\ampere\per\milli\metre} at 140 A and \SI{-4}{\ampere\per\milli\metre} at 190 A (Section~\ref{sec:val-arc});
\item a height controller infers the CTWD from the low-pass-filtered current, as through-the-arc sensing does, and corrects the tool height at \SI{50}{\hertz};
\item the arc and metal-transfer reaction force is applied to the torch.
\end{itemize}
Section~\ref{sec:demo-cosim} shows the effect of the loop on a weaved bead.

\section{From geometry to a build}\label{sec:geometry}
Geometry reaches \ow{} as a parametric part, a mesh or silhouette images. A parametric part (an impeller described by its hub and shroud curves, bore, and the count, backsweep and lean of its blades) is sliced directly. A mesh, from CAD or a scan, is voxelized; the voxelizer fills the interior by a majority vote of ray-crossing parities in three directions, which tolerates missing faces where a flood fill would leak. One or more silhouette images are turned into a solid by extrusion (a top view of a flat part), by revolution (a side view of an axisymmetric part, with the bore or wall thickness supplied), or as the visual hull \cite{laurentini1994} of two or three orthogonal views. The user supplies one dimension, and the build direction is chosen by the check described below. An interface to learned image-to-3-D models is also provided; it has not been run against a live model and is described in Section~\siref{si:learned}.

All routes end in the same object, a \code{VoxelSolid}: an occupancy grid and a spacing. Before planning, the solid is analyzed for the strategy the planner implements, planar layers under a vertical torch with no positioner. Support is propagated upward layer by layer: a voxel is supported if metal lies below it within the reach allowed by a maximum overhang angle (\ang{30} from vertical by default). The check reports the fraction of the volume that overhangs beyond that angle, the fraction that starts in mid-air, and the fraction in features thinner than 0.7 bead widths; it evaluates all six axis-aligned build directions and proposes the best. A part that still fails is reported as needing a positioner, supports or segmentation, and the workflow stops there instead of emitting a program that cannot be built.

The planner then works on any solid. Each slice is converted to a distance field. Closed rings are placed at distances $s/2+m\,s$ from the boundary, where $s$ is the step-over, for as long as there is room for a bead. Regions that the rings leave uncovered by more than $0.7\,s$, typically the mid-line of a wall one bead thick or the center of a boss, receive a single bead along their skeleton. Rings and single beads are labeled as different features, which allows the parameter search to give them different arc power. Medial-axis strategies for WAAM are well established \cite{ding2015path,ding2016mat}; the difference here is that the planner works on any voxel solid without part-specific rules. On the test solids the beads reach at least \SI{98}{\percent} of the area of every slice, and the wire volume is within \SI{10}{\percent} of the solid's (Tables~\siref{tab:generic} and~\siref{tab:fourrecon}). The \code{workflow} module chains planning, thermal simulation and reporting in one call (Section~\siref{si:use}).

\section{Thermal-history maps, screening indicators and the build record}\label{sec:defects}
The history fields of Section~\ref{sec:partscale} are drawn on a vertical section through the part and on horizontal sections (an example for the impeller is shown in Section~\ref{sec:demo-impeller}). They are also mapped to five indicators, each between 0 (no concern) and 1, by a linear ramp between an ``acceptable'' and a ``bad'' value:
\begin{description}
\item[Lack of fusion.] For a voxel onto which a later bead was welded (a neighbor above or beside it deposited more than \SI{5}{\second} later), the shortfall below the solidus, $(T_s-T_\mathrm{reheat})/T_s$, of the highest reheat temperature on the face it shares with that neighbor, ramped from 0 to 0.15. The face temperature is interpolated between the voxel's reheat peak and the neighbor's peak. Free side surfaces are excluded.
\item[Vaporization.] Peak temperature over the boiling point, ramped from 0.85 to 1; a proxy for loss of volatile elements and for spatter. Because the part-scale pool overheats (Section~\ref{sec:partscale}), this indicator measures how far the model's pool overheats, not a physical boiling.
\item[Melt residence.] Time above the liquidus, from 8 to \SI{20}{\second}.
\item[Slow cooling.] Cooling rate through a \SI{150}{\kelvin} window below the solidus, from 100 down to \SI{40}{\kelvin\per\second}; slow solidification coarsens segregation, for example the Laves phase in Inconel 718 \cite{seow2019}.
\item[Time in a critical range.] Time above an alloy-specific temperature since the last melting: the $\beta$ transus for Ti-6Al-4V (prior-$\beta$ grain growth), the onset of grain-boundary liquation for Inconel 718, and \SI{1100}{\celsius} for the steel wire (austenite grain growth). The thresholds per alloy are in Table~\siref{tab:criteria}.
\end{description}
The share of the part's voxels with an indicator above 0.5 is reported for each indicator, and a weighted sum of the five shares, with equal weights by default, gives a single score; the weights are not calibrated, and the separate indicators should be read alongside it (Section~\siref{sec:demo-sweep}).

The indicators are for screening only; their thresholds are engineering starting values that have not been calibrated against sectioned or scanned builds, and the flagged fractions depend on the voxel size. They are intended for comparing settings, materials and regions of a part on one grid, and the percentages must not be read as defect rates. Porosity from hydrogen or contamination is not a thermal-history effect and is not captured. The \code{tune} module searches over the arc-power multiplier of each feature class (a heat-input multiplier at fixed wire feed, not a process setting) and the interpass limit by a cached coordinate search, with each evaluation a full part-scale simulation and the score as objective; Section~\siref{sec:demo-tune} applies it to the impeller.

\begin{figure}[htbp]
\centering
\includegraphics[width=\textwidth]{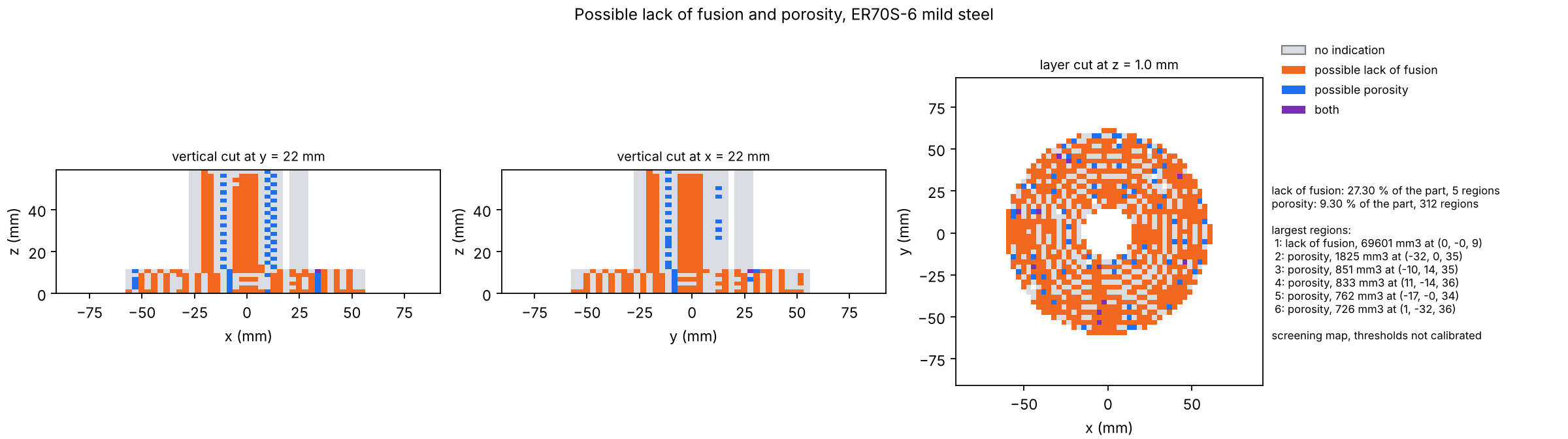}
\caption{Map of possible lack of fusion and porosity in a flanged steel hub (\SI{116}{\milli\metre} flange, 30 layers, \SI{3}{\milli\metre} voxels): two vertical cuts and one layer cut through the places with most marks, and the largest regions. Computed with the earlier rules, in which lack of fusion was judged at the voxel center and fast freezing was marked as possible porosity.}
\label{fig:defectmap}
\end{figure}

\paragraph{Map of possible lack of fusion and porosity} Two of the indicators are combined into a defect map with one mark per voxel: no indicator triggered, possible lack of fusion, possible porosity, or both (Fig.~\ref{fig:defectmap}). Lack of fusion is marked where the lack-of-fusion indicator is 0.5 or more, and in the first layer where the plate under the voxel never reached the solidus. Porosity is marked where the vaporization indicator is 0.5 or more; because this indicator follows the model's pool overheating (Section~\ref{sec:partscale}), the porosity mark is useful only for comparing settings on one grid. An optional mark for cooling through the freezing range fast enough to trap gas (a ramp from 800 to \SI{2500}{\kelvin\per\second}) is off by default because it failed against radiographs (Section~\ref{sec:val-pioneer}). The reheating that decides lack of fusion is judged on the face a voxel shares with the later-deposited neighbor (the shared-face rule). Some results below were obtained with the earlier rules, which judged it at the voxel center and included the fast-freezing mark by default; they are labeled as such, and Section~\siref{si:versions} gives the software release behind each result. Adjacent marked voxels are grouped into regions, and each region is listed with its volume, position, layer range and cause.

The map shows where the thermal history is least favorable, not how much of the part is defective. On a $40\times40\times\SI{12}{\milli\metre}$ steel block with the default process, the share marked as possible porosity, all of it from the vaporization rule, is 29, 24 and \SI{14.5}{\percent} at 3, 2 and \SI{1.5}{\milli\metre} voxels. It is therefore not converged with grid size, and it follows the overheating of the unresolved pool. The share marked as possible lack of fusion is 8.0 to \SI{8.8}{\percent} over the same grids with the shared-face rule, against 15 to \SI{16}{\percent} with the earlier voxel-center rule. This share is nearly independent of the grid but still higher than is found in well-made deposits, because the part-scale model does not resolve how neighboring beads remelt each other.

\paragraph{Build record} One call plans a part, simulates its thermal history, draws the defect map, estimates distortion and writes a record of the simulated build. The record lists the part's identity and geometry digest, the software version, the process settings, the plan, the start time, wait and arc-start temperature of every layer, the evidence (thermal summary, defect map, distortion, cost estimate), and checks against limits that the user states; each check carries the validation status of the model it rests on. The record is sealed with a digest so that later changes are detected. The record is not a certificate of conformity, and its summary page states this at the top, because qualification of arc-deposited parts rests on witnessed builds, test pieces and inspection. The record format, the default checks and the optional melt-pool checks are described in Section~\siref{si:record}.

\section{Verification}\label{sec:verification}
\begin{figure}[htbp]
\centering
\includegraphics[width=\textwidth]{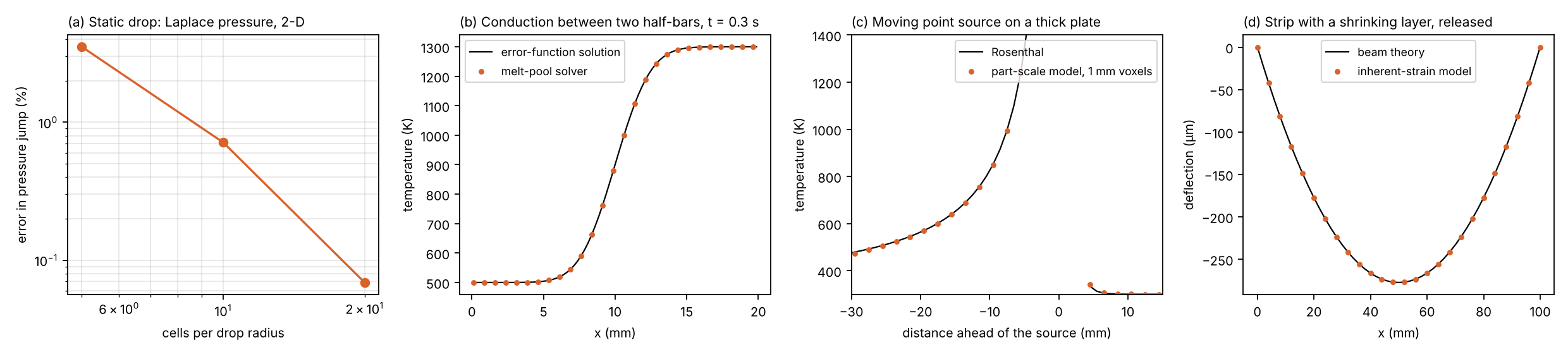}
\caption{Four of the verification tests, rerun for this figure. (a) Error in the pressure jump across a static two-dimensional drop against resolution. (b) Temperature across two half-bars initially at 500 and \SI{1300}{\kelvin}, melt-pool solver against the error-function solution. (c) Temperature along the line of travel, \SI{0.5}{\milli\metre} below the surface, for a \SI{1}{\kilo\watt} source moving at \SI{5}{\milli\metre\per\second}: part-scale model against Rosenthal's solution outside the source region. (d) Deflection of a strip after a shrinking top layer is released: inherent-strain model against beam theory.}
\label{fig:verif}
\end{figure}

Each numerical component is tested against an analytic solution or a conservation statement (Table~\ref{tab:verif}, Fig.~\ref{fig:verif}). The tests are part of the package and run in continuous integration. They establish that the equations are solved correctly; whether the equations and inputs describe a real arc is the subject of Section~\ref{sec:validation}.

\begin{table}[htbp]
\centering\small
\caption{Verification tests and results. Details and further tests are in Section~\siref{si:verification}.}
\label{tab:verif}
\begin{tabular}{p{3.0cm}p{6.6cm}p{4.6cm}}
\toprule
Component & Test & Result \\
\midrule
Surface tension & Laplace pressure jump of a static drop & error \SI{3.5}{\percent}, \SI{0.7}{\percent}, \SI{0.07}{\percent} at 5, 10, 20 cells per radius (2-D); spurious currents below \SI{1}{\centi\metre\per\second} \\
Energy, melt pool & conduction between two half-bars & within \SI{0.4}{\kelvin} of an \SI{800}{\kelvin} step \\
Enthalpy & inversion temperature to enthalpy to temperature across the mushy range & exact to round-off \\
Free surface & metal volume while depositing & equals fed volume to $10^{-6}$ \\
Part-scale thermal & moving point source on a thick plate \cite{rosenthal1946} & mean error \SI{0.3}{\percent}, maximum \SI{4}{\percent}, 5--15 mm from the source, \SI{1}{\milli\metre} voxels \\
Part-scale thermal & energy balance with deposition and losses & closes to $10^{-6}$ \\
Inherent strain & uniform shrinkage patch test; strip with a shrinking layer & stress-free; curvature within \SI{0.1}{\percent} of beam theory \\
Kinematics & Jacobian against finite differences; inverse-kinematics round trip & agree; \SI{0.1}{\milli\metre} \\
Planner and engine & forward kinematics, planner against PyBullet & \SI{e-6}{\metre} \\
Contact angle & sessile drop on frozen metal, set to \ang{60}, \ang{90}, \ang{120} & 63--\ang{66}, \ang{90}, 114--\ang{118} \\
Flexible arm & hold position; \SI{2}{\milli\metre}, \SI{3}{\hertz} weave & \SI{0.01}{\milli\metre}; tracked within \SI{0.2}{\milli\metre} \\
Mesh intake & four solids as unscaled, rotated meshes with \SI{2}{\percent} of faces deleted & overlap 0.87--0.96, volume within \SI{3}{\percent} \\
\bottomrule
\end{tabular}
\end{table}

\section{Validation against experiments}\label{sec:validation}
Table~\ref{tab:valsummary} lists every comparison with measurements, a specification or a manual, how each was tested, and its outcome. A comparison is called a blind pass only if every input was fixed before the measurements were examined. Where a first attempt failed and the model was changed, both are reported, and the changed model is marked as calibrated. Comparisons that failed without a change are reported as failures. Of the fifteen comparisons, two are blind passes, five needed calibration or a fit (four of them after the defaults or a first model form had failed), three failed, one is a partial result obtained with the measurements known, one led to a model being replaced, one is a sensitivity finding, and two are checks against a specification or a manual only. For the PIONEER comparisons the order of events is recorded in dated files, written by the authors and not independently time-stamped; for the four-layer wall and the arc-current comparison no dated record was written before the runs, and the order is stated in Sections~\ref{sec:val-wall} and~\ref{sec:val-arc} and in Section~\siref{si:val-wall}. The settings frozen for the PIONEER comparisons, and what was known when they were frozen, are in the dated \code{PREREGISTRATION.md} files of \code{examples/validation\_pioneer\_timing} and \code{examples/validation\_pioneer\_extra}. The scripts for all comparisons are in the \code{examples/validation\_*} directories, and details are in Section~\siref{si:validation}.

\begin{table}[htbp]
\centering\footnotesize
\caption{Comparisons with measurements. ``Blind pass'': all inputs fixed before the data were examined. ``Calibrated'': a setting or model form chosen with the data in view. Counts in the text are taken from this table.}
\label{tab:valsummary}
\begin{tabular}{@{}>{\raggedright\arraybackslash}p{2.6cm}>{\raggedright\arraybackslash}p{2.0cm}>{\raggedright\arraybackslash}p{3.3cm}>{\raggedright\arraybackslash}p{3.9cm}>{\raggedright\arraybackslash}p{2.4cm}@{}}
\toprule
Comparison & Data & How tested & Result & Status \\
\midrule
Plate temperature, four-layer wall (\S\ref{sec:val-wall}) & Ding et al.; NAFEMS file \cite{ding2011,nafemswaam} & inputs fixed before the data were opened & max.\ error \SI{14}{\kelvin} at four thermocouples, first layer & blind pass \\
Plate bow and stress, same wall (\S\ref{sec:val-wall}) & Ding et al.; NAFEMS file & along-bead convention adopted after the first form fell short & bow 2.55--2.68 mm of 3.4 mm; stress within about \SI{30}{\mega\pascal} above \SI{5}{\milli\metre}, low near the base & calibrated \\
Bead width and height (\S\ref{sec:val-bead}) & Elsokaty et al.\ \cite{elsokaty2023} & mushy-zone setting chosen on bead 1 & width $+8$ to $+18$\%; height $-5$ to $-15$\% & calibrated (partial) \\
Wire feed against current (\S\ref{sec:val-arc}) & Fernandes et al.\ \cite{fernandes2013}; Elsokaty et al. & earlier assumption tested; constants chosen after the comparison & earlier assumption failed; current relation 8\% RMS error on 24 points & model replaced \\
Mean current against CTWD (\S\ref{sec:val-arc}) & H\"olscher et al.\ \cite{holscher2021data} & reference current from the training ramp; held-out repeat & MAE \SI{5.9}{\ampere} at \SI{3.4}{\metre\per\minute}; fails at \SI{2.5}{\metre\per\minute} & blind pass (one wire feed) \\
Current response to torch oscillation (\S\ref{sec:val-arc}) & Ushio and Mao \cite{ushio1997} & digitized figure; dynamic arc added afterwards & quasi-static 10--15 times too weak; dynamic 1.2--3 times too weak & fail \\
Plate temperature, 32-layer walls (\S\ref{sec:val-pioneer}) & PIONEER \cite{pioneer2025} & defaults frozen; fixture and efficiency then fitted on the \SI{60}{\second} wall & defaults 42--\SI{83}{\kelvin} low; after the fit, MAE 10.4 and \SI{11.5}{\kelvin} on two other walls & fail (defaults); calibrated; thermocouple position uncertain \\
Effect of recorded robot timing (\S\ref{sec:val-pioneer}) & PIONEER & four timing variants; paired block bootstrap & MAE changes by \SI{2.0}{\kelvin} or less & finding; depends on thermocouple position \\
Layer height against dwell (\S\ref{sec:val-pioneer}) & PIONEER & option added after seeing the data; one width fitted & default MAE \SI{0.20}{\milli\metre}; option within \SI{0.023}{\milli\metre} & fail (default); calibrated \\
Plate bow, 32-layer walls (\S\ref{sec:val-pioneer}) & PIONEER scans & settings transferred unchanged; measurements known & 0.92--0.93 mm against 1.06--1.78 mm; no dwell trend & partial; not blind \\
Defect map against radiographs (\S\ref{sec:val-pioneer}) & PIONEER & default thresholds; earlier and current rules & earlier rules: porosity share did not follow the radiographs (worst wall flagged least); current rules: misses both rejected walls; false lack-of-fusion marks in both & fail \\
Distortion of a multi-bead block (\S\ref{sec:val-block}) & Li et al.\ \cite{li2021} & two shrinkage fractions fitted to four patterns & cannot rank the patterns; fitted setting fails on the wall & fail \\
Arm geometry, loads, path accuracy (\S\ref{sec:val-robot}) & ABB specification \cite{abbirb2600} & against catalog values & geometry agrees; path error of the same order; settling 4--6 times slow & specification only \\
Gear lost motion (\S\ref{sec:val-robot}) & Slamani et al.\ (IRB 1600) \cite{slamani2012backlash} & gap and friction fitted on another arm & \SI{92}{\micro\metre} against roughly 40--\SI{130}{\micro\metre} & fitted \\
Exported RAPID and G-code (\S\ref{sec:val-robot}) & ABB manual \cite{abbarc} & syntax and read-back check of the text & four faults found and fixed & not run on a controller \\
\bottomrule
\end{tabular}
\end{table}

\subsection{Temperature and distortion of a four-layer wall}\label{sec:val-wall}
The benchmark is the steel wall of Ding et al.\ \cite{ding2011}, which NAFEMS has made a challenge problem and for which the measurements are published as a data file \cite{nafemswaam}: an S355 plate of $500\times60\times12$ mm on a water-cooled backing, a wall \SI{5}{\milli\metre} wide in \SI{2}{\milli\metre} layers, \SI{2495}{\watt} at an efficiency of 0.9, \SI{8.33}{\milli\metre\per\second}, and \SI{400}{\second} between layers.

\paragraph{Temperature} The part-scale thermal model was run with the package's built-in steel and the benchmark's power, speed and cooling coefficients, on \SI{1}{\milli\metre} voxels, before the thermocouple data were opened. Table~\ref{tab:thermo} compares the peak temperatures of the first layer. The largest error is \SI{14}{\kelvin}; the exact agreement at the first thermocouple is partly fortuitous, since the gradient there is steep. The temperature at the arc start point before the next layer is 33--\SI{35}{\celsius}, against 38--\SI{44}{\celsius} measured.

\begin{table}[htbp]
\centering\small
\caption{Peak temperature at the four thermocouples of the benchmark wall in the first layer. The model was run before the data were read.}
\label{tab:thermo}
\begin{tabular}{lrr}
\toprule
Thermocouple & Measured (\si{\celsius}) & \ow{} (\si{\celsius}) \\
\midrule
Plate top, \SI{5}{\milli\metre} from the wall center & 364 & 364 \\
Plate top, \SI{20}{\milli\metre} from the wall center & 103 & 89 \\
Plate underside, under the wall & 192 & 178 \\
\SI{8}{\milli\metre} below the plate top, under the wall & 222 & 210 \\
\bottomrule
\end{tabular}
\end{table}

\begin{figure}[htbp]
\centering
\includegraphics[width=\textwidth]{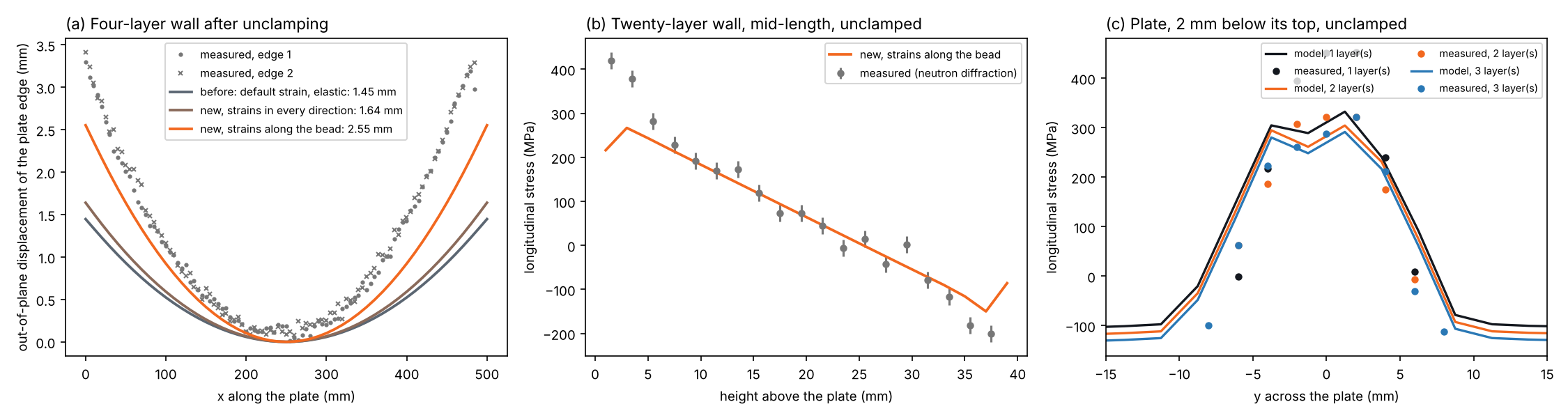}
\caption{Benchmark wall of Ding et al.\ \cite{ding2011,nafemswaam}. (a) Out-of-plane displacement of the plate edges after unclamping the four-layer wall: measurements and three models. (b) Longitudinal stress up a twenty-layer wall at mid-length. (c) Longitudinal stress across the plate, \SI{2}{\milli\metre} below its top, for one, two and three layers.}
\label{fig:ding}
\end{figure}

\paragraph{Distortion} After unclamping, the long edges of the plate bow by about \SI{3.4}{\milli\metre} over \SI{500}{\milli\metre} (Fig.~\ref{fig:ding}a). The linear-elastic inherent-strain model, with its default strain and the benchmark's elastic constants, gave \SI{1.45}{\milli\metre}, independent of the mesh. The default strain leaves a thin wall at only $(1-\nu)$ of yield, and the plate under the bead, which also yields, did not shrink at all. The second option of Section~\ref{sec:distortion} addresses both. With shrinkage applied in every direction it gave \SI{1.64}{\milli\metre}; with shrinkage along the bead only, the usual assumption for a long weld, it gave \SI{2.55}{\milli\metre}, or \SI{75}{\percent} of the measurement (2.55 to \SI{2.68}{\milli\metre} over four meshes). The result is not blind, because the along-bead convention was adopted after the first form had been seen to fall short.

With that convention fixed and nothing else adjusted, the model was run for the other samples of the benchmark. The longitudinal stress in a twenty-layer wall follows the neutron-diffraction measurements from \SI{5}{\milli\metre} above the plate to the top within about \SI{30}{\mega\pascal}, and is too low in the lowest \SI{4}{\milli\metre} (220--\SI{270}{\mega\pascal} against 380--\SI{420}{\mega\pascal}; Fig.~\ref{fig:ding}b). In the plate, \SI{2}{\milli\metre} under the bead, it is 332, 304 and \SI{291}{\mega\pascal} for one, two and three layers against 451, 322 and \SI{287}{\mega\pascal} (Fig.~\ref{fig:ding}c). The model has no strain hardening, holds the whole underside where the experiment used six clamps, and needs the direction of the bead in each element, which the general part workflow does not yet supply, so its use is limited to straight walls. Section~\ref{sec:demo-impeller} reports exploratory impeller displacements using settings calibrated on steel walls.

\subsection{Thirty-two-layer walls: an error budget for plate temperature}\label{sec:val-pioneer}
The open repository of the PIONEER project \cite{pioneer2025} documents thirty-two-layer ER70S-6 walls ($185\times5\times50$ mm on a $250\times150\times12$ mm plate; 131 A, 13.4 V, \SI{4}{\metre\per\minute}, \SI{10}{\milli\metre\per\second}) built with dwells of 0 to \SI{240}{\second}. The robot's tool position, the arc signals and plate thermocouples were recorded at about \SI{32}{\hertz}, together with the process plan, 3-D scans of each plate in and out of its fixture, wall heights and radiographs. We used the data for four checks: the plate temperature of a longer build and the effect of replaying the recorded robot timing; layer height against dwell; plate bow; and the defect map. The settings frozen before each set of runs are listed in dated files (Section~\siref{si:validation}); because these files were committed to the repository only after some of the runs, the repository history does not independently date the earlier runs. For the last three checks the measured heights, bow and radiograph results were already known to us, so the first runs for these checks used settings copied unchanged from earlier studies; options added after these runs are identified where they are used.

\paragraph{Thermocouple position} The fixture, the plate grade and the thermocouple positions are not documented in the repository. We located one thermocouple, TC3, by matching the providers' virtual probe \code{probe\_T\_basePlate\_T3} in their finite-element model, which places it \SI{10}{\milli\metre} from the wall centerline and \SI{10}{\milli\metre} below the plate top. Tannous et al.\ \cite{tannous2026}, who calibrated a thermal simulation on the same walls, place the M1 thermocouples on the top surface of the plate, \SI{5}{\milli\metre} from the wall centerline, which is \SI{2.5}{\milli\metre} from the face of the \SI{5}{\milli\metre} wall, and do not number them. They fitted an arc efficiency of 0.57 and a single lumped surface coefficient of \SI{25}{\watt\per\metre\squared\per\kelvin} for these walls with an OpenFOAM model. The two calibrations are not directly comparable, because the probe positions and the boundary treatments differ, but their much lower efficiency is consistent with a probe closer to the deposit. The sensitivity study of Table~\siref{tab:si-pioneer-probe} moves the probe by up to \SI{5}{\milli\metre} sideways and \SI{2}{\milli\metre} vertically but does not include that top-surface position, where a probe closer to the deposit would read hotter. Part of the cold bias reported below, which we attribute to heat loss through the fixture, may therefore come from the probe position, and the fixture fit and the error budget in Table~\ref{tab:budget} hold only for the probe position we used.

\begin{figure}[htbp]
\centering
\IfFileExists{figures/pioneer_timing.pdf}{\includegraphics[width=\textwidth]{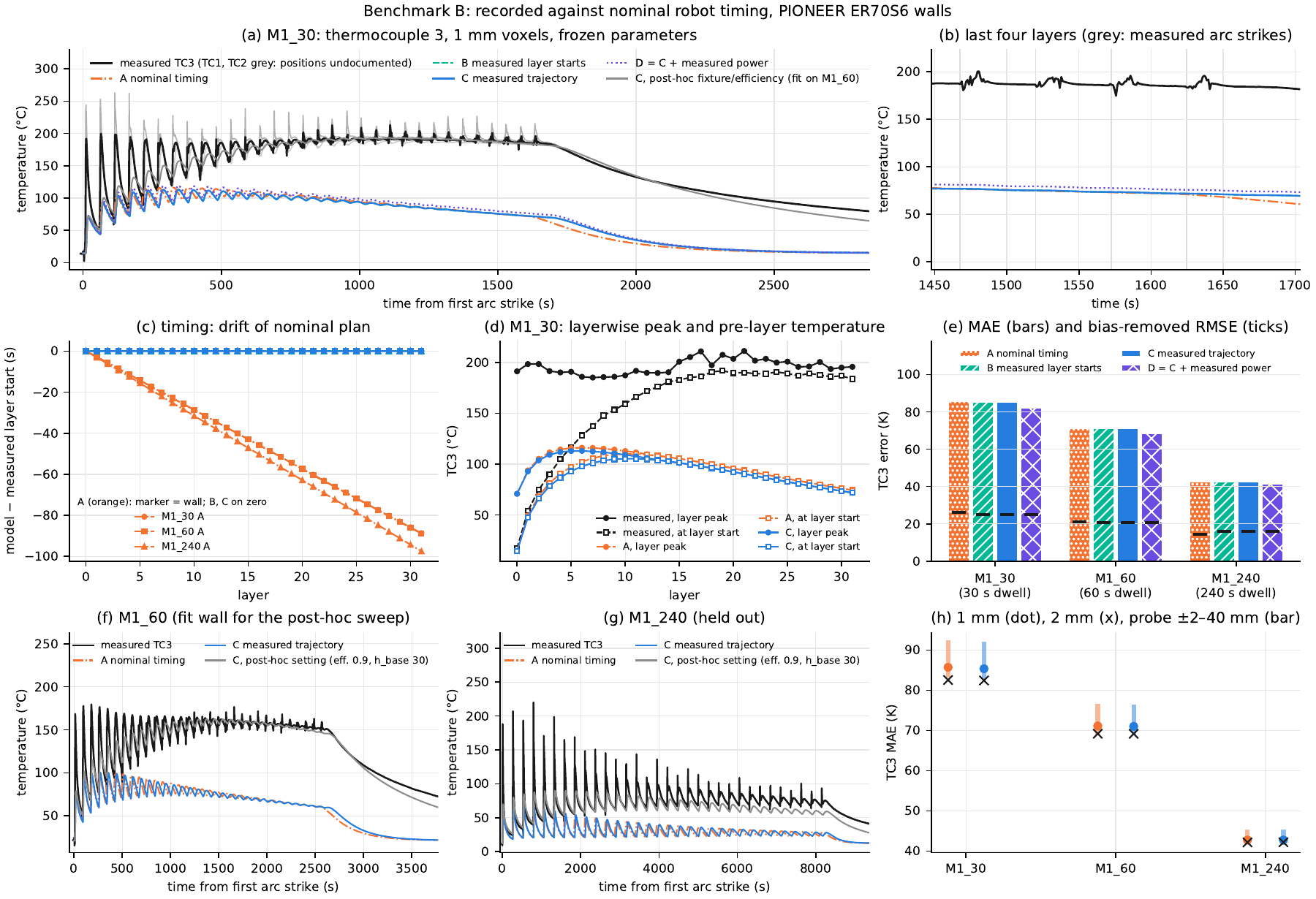}}{\fbox{\parbox{0.95\textwidth}{\centering Missing file \texttt{figures/pioneer\_timing.pdf}.}}}
\caption{Plate temperature of the PIONEER walls \cite{pioneer2025} at thermocouple TC3: measurement and the thermal model with nominal timing (A), measured layer starts (B), recorded tool position and arc (C), and recorded power (D), with the package defaults, and with the fixture coefficient and efficiency fitted on the \SI{60}{\second} wall (gray). Panels give the time histories, the per-layer peaks and start times, the error, and the paired differences between timing variants.}
\label{fig:pioneer-timing}
\end{figure}

\paragraph{Temperature and timing} The thermal model was run four ways on one grid: with the nominal timing of the process plan (A); with the measured start of every layer (B); with the recorded tool position and arc state at \SI{32}{\hertz} (C); and as C with the recorded electrical power (D). With the package defaults (efficiency 0.8, $h_\mathrm{base}=\SI{200}{\watt\per\metre\squared\per\kelvin}$) the predicted TC3 temperature is 42 to \SI{83}{\kelvin} too low on all three complete walls (dwell 30, 60 and \SI{240}{\second}; \SI{2}{\milli\metre} voxels; 86, 71 and \SI{43}{\kelvin} on \SI{1}{\milli\metre} voxels). The modeled plate also cools to ambient within about \SI{850}{\second} of the last layer, whereas the measured plate stays near \SI{95}{\celsius}, which indicates that much less heat leaves through this fixture than the default assumes. A sweep of $h_\mathrm{base}$ and the efficiency on one wall (\SI{60}{\second}), added after these runs and recorded as an amendment to the frozen plan, selected 0.9 and \SI{30}{\watt\per\metre\squared\per\kelvin}. On the two walls not used in the sweep, the mean absolute error with nominal timing is then 10.4 and \SI{11.5}{\kelvin}, with the highest temperature still 13 and \SI{127}{\kelvin} low (Fig.~\ref{fig:pioneer-timing}). The fit is therefore a calibration on one wall, tested on the other two.

The plan underestimates each gap between layers by about \SI{2.8}{\second}, so nominal timing runs 89 to \SI{97}{\second} early by the last layer. With the fitted settings, replaying the recorded timing lowers the error by \SI{2.0}{\kelvin} (\SI{95}{\percent} interval 0.9--3.1) at \SI{30}{\second} dwell, by \SI{1.1}{\kelvin} at \SI{60}{\second} and not at all at \SI{240}{\second}, and slightly raises the RMS error. Variants B and C give the same result, which shows that the effect comes from the start time of each layer rather than from the speed within a pass. With the default settings the timing effect is hidden by the bias; on \SI{1}{\milli\metre} voxels A and C differ by 0.35, 0.10 and \SI{0.00}{\kelvin} at 30, 60 and \SI{240}{\second} dwell, with every interval containing zero. With the default settings on \SI{1}{\milli\metre} voxels, replaying the recorded power (D) reduces the error by 1.2 to \SI{3.2}{\kelvin}, an effect of energy input rather than timing; with the fitted settings it raises the error by \SI{3.0}{\kelvin} at \SI{30}{\second} dwell and lowers it by \SI{1.7}{\kelvin} at \SI{240}{\second}.

Table~\ref{tab:budget} collects these effects, all taken from the runs above and from Tables~\siref{tab:si-pioneer-sweep}--\siref{tab:si-pioneer-timing}. At the probe position used, the fixture coefficient $h_\mathrm{base}$ dominates: it changes the mean error by \SI{57}{\kelvin} and the mean plate-temperature error by \SI{57}{\kelvin}, roughly thirty times the effect of the recorded robot timing. Arc efficiency has the next largest effect. Voxel size, probe offsets of a few millimeters, timing and the recorded power each change the error by a few kelvin.

\begin{table}[htbp]
\centering\small
\caption{Error budget for the TC3 temperature of the PIONEER walls: change in the mean absolute error (MAE) when one input is changed. From Tables~\siref{tab:si-pioneer-sweep}--\siref{tab:si-pioneer-timing}; \SI{2}{\milli\metre} voxels unless stated. The ranking holds for the probe position used (see text).}
\label{tab:budget}
\begin{tabular}{>{\raggedright\arraybackslash}p{5.4cm}>{\raggedright\arraybackslash}p{5.0cm}>{\raggedright\arraybackslash}p{3.6cm}}
\toprule
Input changed & Conditions & Change in MAE (K) \\
\midrule
Fixture coefficient $h_\mathrm{base}$, 200 to \SI{30}{\watt\per\metre\squared\per\kelvin} & M1\_60, variant C, efficiency 0.9 & 57 (64.5 to 7.8) \\
Arc efficiency, 0.7 to 0.9 & M1\_60, variant C, $h_\mathrm{base}$ 30 or 200 & 18 or 10 \\
Recorded power (D against C) & defaults, \SI{1}{\milli\metre} voxels & 1.2 to 3.2 \\
Voxel size, 2 to \SI{1}{\milli\metre} & defaults, variant A & 0.6 to 3.1 \\
Probe moved by \SI{2}{\milli\metre} ($y$ or $z$), or \SI{5}{\milli\metre} sideways & defaults and fitted settings, variant C & 0 to 2.2; up to 6.4 \\
Recorded timing (A against C) & fitted settings; defaults & up to 2.0; up to 0.4 \\
Probe at the top-surface position of \cite{tannous2026} & & not tested \\
\bottomrule
\end{tabular}
\end{table}

\begin{figure}[htbp]
\centering
\IfFileExists{figures/pioneer_extra.pdf}{\includegraphics[width=\textwidth]{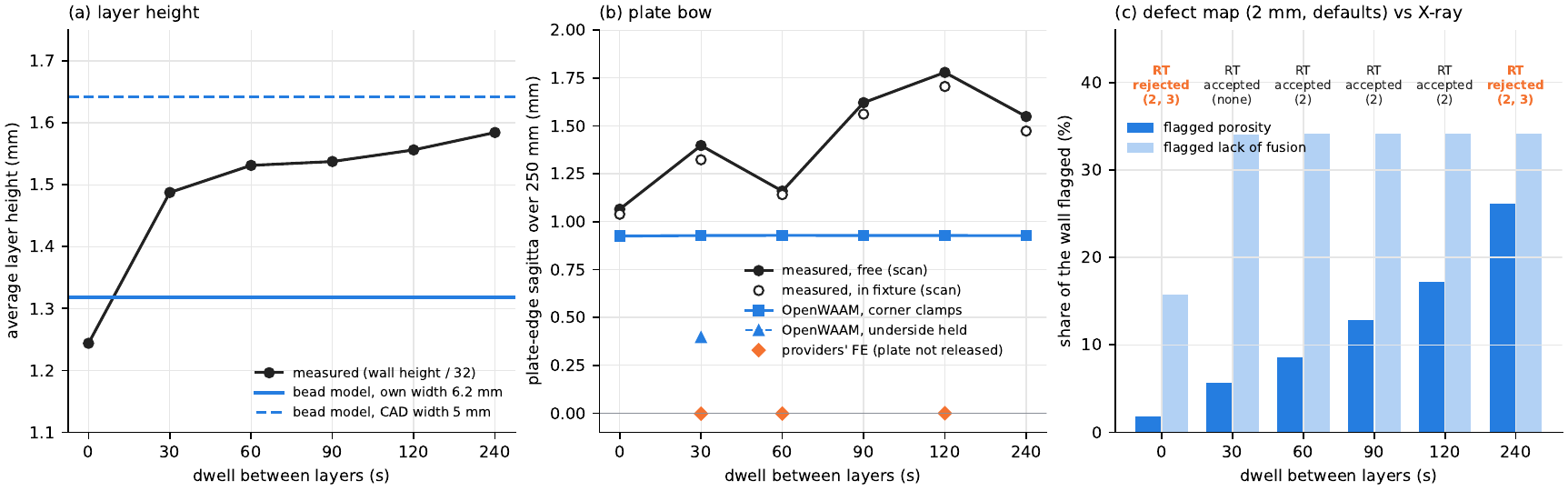}}{\fbox{\parbox{0.95\textwidth}{\centering Missing file \texttt{figures/pioneer\_extra.pdf}.}}}
\caption{PIONEER walls against dwell \cite{pioneer2025}. (a) Average layer height: measured against the bead model. (b) Sagitta of the long plate edges over \SI{250}{\milli\metre} from the 3-D scans, free and in the fixture, against the prediction transferred unchanged from the four-layer wall (with the measurements known), with two clamp assumptions, and the providers' finite-element result. (c) Share flagged by the defect map (\SI{2}{\milli\metre} voxels, earlier rules), with the radiograph result and indication codes (2 porosity, 3 grouped porosity).}
\label{fig:pioneer-extra}
\end{figure}

\paragraph{Layer height} The bead model of Section~\ref{sec:robot} gives one layer height, \SI{1.32}{\milli\metre} on a \SI{6.2}{\milli\metre} bead, for every dwell. The measured average rises from \SI{1.24}{\milli\metre} without dwell to \SI{1.58}{\milli\metre} at \SI{240}{\second} (mean absolute error \SI{0.20}{\milli\metre}; Fig.~\ref{fig:pioneer-extra}a). The scans explain the difference, because the cross-section per layer is nearly constant (8.0 to \SI{8.7}{\milli\metre\squared}, consistent with a recorded wire feed of 4.3 to \SI{4.45}{\metre\per\minute}, higher than planned), while the effective width increases from 5.1 to \SI{6.8}{\milli\metre}. Mass is conserved, but the temperature dependence of the width is not in the default model. An option added after these measurements had been seen scales the width by $\sqrt{(T_s-T_\mathrm{ref})/(T_s-T)}$, the dependence of pool width on the temperature $T$ of the metal ahead of a moving point source \cite{rosenthal1946}, with $T$ the mean landing temperature from the thermal model and $T_\mathrm{ref}$ that of a reference bead of known width. The exponent is not fitted; only the reference width is (\SI{5.36}{\milli\metre}, on the \SI{60}{\second} wall). The other five walls then fall within \SI{0.023}{\milli\metre} (mean absolute error \SI{0.016}{\milli\metre}, against 0.19 before; \SI{0.014}{\milli\metre} leave-one-out). The form was chosen after the measurements had been seen.

\paragraph{Plate bow} From the scans, the long edges of the released plates bow by 1.06 to \SI{1.78}{\milli\metre} over \SI{250}{\milli\metre}, with no monotonic trend in dwell, and by almost as much in the fixture. The inherent-strain model with the setting chosen on the four-layer wall (Section~\ref{sec:val-wall}), transferred unchanged although the measurements were known, and with the four corner clamps seen in the scans, predicts 0.92 to \SI{0.93}{\milli\metre} for every wall, 52 to \SI{87}{\percent} of the measured values (Fig.~\ref{fig:pioneer-extra}b). It under-predicts by about a third, against a quarter on the wall it was chosen on, and does not resolve dwell. Holding the whole underside reduced the predicted bow from 0.92--0.93 mm to \SI{0.40}{\milli\metre}. Without the plate's plastic zone the bow is \SI{0.89}{\milli\metre}, so the prediction comes almost entirely from shrinkage of the wall. The providers' finite-element model keeps the plate clamped and gives no bow after release.

\paragraph{Defect map} Two of the six walls, those with no dwell and with \SI{240}{\second} dwell, were rejected on radiographs for porosity. With the earlier rules and on the \SI{2}{\milli\metre} grid, the defect map flagged porosity only through fast freezing; the flagged share rose with dwell from 2 to \SI{26}{\percent}, and the worst wall was flagged least (Fig.~\ref{fig:pioneer-extra}c). The map also flagged 16 to \SI{34}{\percent} of each wall, mostly its central column of voxels, for lack of fusion, which no radiograph shows. Porosity in these walls most likely arises from gas and shielding, which the thermal history does not represent, and the lack-of-fusion marks are an artifact of a grid only two to three voxels across the wall: on \SI{1}{\milli\metre} voxels the wall with \SI{30}{\second} dwell, which the radiograph accepted without indications, is \SI{2.3}{\percent} flagged for lack of fusion instead of 34, and \SI{2.1}{\percent} for porosity instead of 5.7. The current rules judge fusion on the shared face and turn the fast-freezing mark off by default (Section~\ref{sec:defects}). Lack of fusion then falls to 3 to \SI{17}{\percent} at \SI{2}{\milli\metre} and \SI{1.9}{\percent} at \SI{1}{\milli\metre}, and no wall is marked for porosity. The remaining lack-of-fusion marks still have no counterpart on the radiographs and still rise with dwell, and the map now misses the two rejected walls instead of ranking them wrongly; the comparison is therefore a failure under both sets of rules.

\FloatBarrier

\subsection{Bead shape}\label{sec:val-bead}
Elsokaty et al.\ \cite{elsokaty2023} tabulate the width ($\pm$\SI{0.5}{\milli\metre}) and height ($\pm$\SI{0.2}{\milli\metre}) of three ER70S-6 beads deposited with \SI{1.2}{\milli\metre} wire on mild steel, with their current, voltage, wire feed and travel speed (heat inputs 212, 389 and \SI{578}{\joule\per\milli\metre}). Each was simulated on \SI{0.4}{\milli\metre} cells long enough to leave a steady frozen stretch.

\begin{figure}[htbp]
\centering
\includegraphics[width=\textwidth]{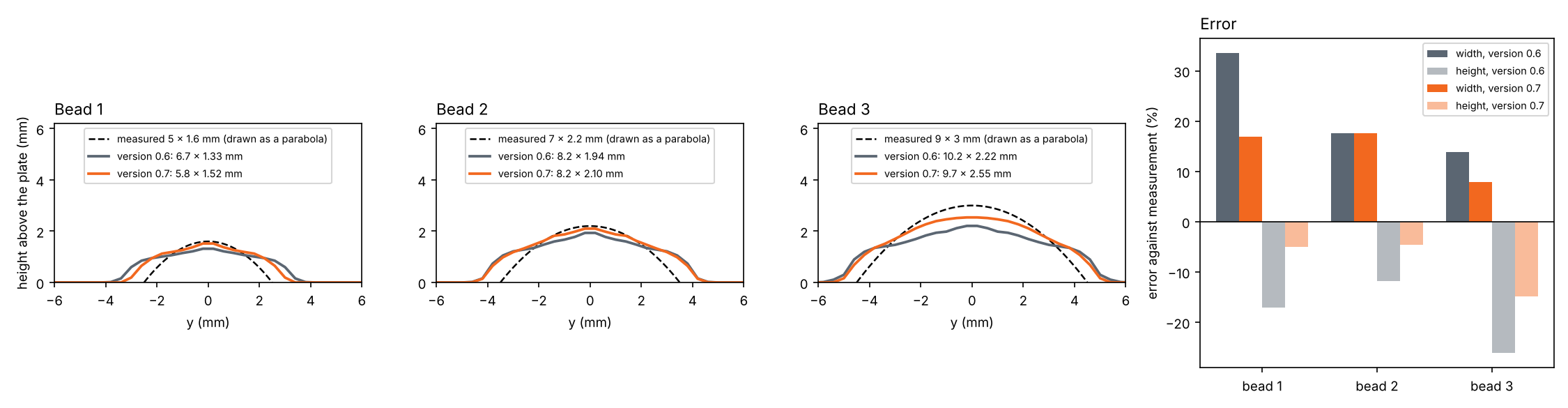}
\caption{Cross-sections of the three beads: mean profile of the steady frozen stretch for the earlier and the new defaults, with the measured width and height drawn as a parabola for scale (the measured profile itself is not published). Right: errors in width and height.}
\label{fig:beads}
\end{figure}

With the earlier melt-pool defaults the beads were flat-topped slabs, 14 to \SI{34}{\percent} too wide and 12 to \SI{26}{\percent} too low (Table~\ref{tab:beads}, Fig.~\ref{fig:beads}). On the first bead we then changed one setting at a time (Table~\siref{tab:beadvar}). A contact angle of \ang{120} in place of \ang{90} narrowed the bead by \SI{8}{\percent}. A smaller arc heat radius, a reversed surface-tension gradient and more concentrated arc forces each changed the width by \SI{3}{\percent} or less. Cooler droplets raised the bead but left it unfused to the plate, and were rejected. The mushy-zone setting had the largest effect. Letting metal stop flowing at a solid fraction of 0.3 instead of 0.95, with a drag constant of $10^9$ instead of $10^7$, gave $5.9\times1.52$ mm against the measured $5.0\times1.6$ mm. In the model the width is set by how far the fed metal spreads over the cold plate before it stops, not by the arc or the contact line.

These two values became the new defaults and were applied unchanged to the other two beads. Heights are then within 5 to \SI{15}{\percent} and widths within 8 to \SI{18}{\percent} of the measurements; two of the three heights fall inside the stated measurement uncertainty, and none of the widths does. The setting was chosen by a single trial on one bead and is not derived from solidification data. Penetration remains shallow (0.3 to \SI{1.1}{\milli\metre}). With the earlier settings a \SI{0.3}{\milli\metre} grid made the first bead wider; that grid check has not been repeated with the current settings. The source describes neither how the beads were measured nor the transfer mode.

In the steady frozen stretch the deposited area equals the fed area to within \SI{8}{\percent}, but this agreement does not by itself validate the bead shape. Detached fragments of metal smaller than a cell are removed and their volume is fed back under the wire, so metal volume is conserved by construction while the metal is relocated. In the single-bead run of Fig.~\ref{fig:meltpool} (\SI{0.3}{\milli\metre} cells) about \SI{45}{\percent} of the fed volume passed through this step at least once; the share was not recorded for the three validation beads. The area check therefore confirms conservation, and the bead shape may still depend on this numerical step until the grid study is repeated with the current settings.

\begin{table}[htbp]
\centering\small
\caption{Width $\times$ height (mm) of three ER70S-6 beads \cite{elsokaty2023} and of the simulated beads, steady frozen stretch, \SI{0.4}{\milli\metre} cells. The mushy-zone setting of the new defaults was chosen on bead 1.}
\label{tab:beads}
\begin{tabular}{llllll}
\toprule
Bead & Heat input & Measured & Earlier defaults & New defaults & Error, new (width, height) \\
\midrule
1 & \SI{212}{\joule\per\milli\metre} & $5.0\times1.6$ & $6.7\times1.33$ & $5.9\times1.52$ & $+17$\%, $-5$\% \\
2 & \SI{389}{\joule\per\milli\metre} & $7.0\times2.2$ & $8.2\times1.94$ & $8.2\times2.10$ & $+18$\%, $-5$\% \\
3 & \SI{578}{\joule\per\milli\metre} & $9.0\times3.0$ & $10.3\times2.22$ & $9.7\times2.55$ & $+8$\%, $-15$\% \\
\bottomrule
\end{tabular}
\end{table}

\subsection{Arc response}\label{sec:val-arc}
In the earlier arc model the arc current and the wire feed were independent inputs, most of the shipped cases paired 150 A with \SI{4.8}{\metre\per\minute}, and in the co-simulation the current followed the CTWD along a straight line of \SI{-4}{\ampere\per\milli\metre}. We tested these assumptions against the melting-rate relation $v_w=aI+bLI^2$ with four published pairs of constants for \SI{1.2}{\milli\metre} steel wire \cite{fernandes2013,madigan1995}, against 24 measured sets of wire feed, current and energized wire length in short-circuit transfer \cite{fernandes2013}, and against the two current and wire-feed pairs of the bead study \cite{elsokaty2023}.

The assumptions did not hold (Table~\ref{tab:arc}, Fig.~\siref{fig:si-arc}). At 140 A and a \SI{12}{\milli\metre} extension the four sets of constants give a slope of $-1.8$ to \SI{-2.5}{\ampere\per\milli\metre}. The assumed constant was 1.6 to 2.2 times too steep and is reached only near 190 to 230 A, because the slope grows roughly with the square of the current. A wire feed of \SI{4.8}{\metre\per\minute} draws 172 to 196 A at that extension, not 150 A, so those cases deposited the right amount of metal with 15 to \SI{30}{\percent} too little current. The pair used for three of the part-scale studies of Section~\siref{si:results}, 140 A with \SI{3.6}{\metre\per\minute}, lies within the spread of the four sets (135 to 157 A).

The process description now carries the melting relation, with the constants of Richardson et al.\ as tabulated in \cite{fernandes2013}. These reproduce the 24 measured wire feeds with an RMS error of \SI{8}{\percent} (the other sets: 11, 20 and \SI{26}{\percent}) and give 167 and 189 A for the two measured pairs at an assumed \SI{13}{\milli\metre} extension, against 164 and 190 A. The co-simulation takes the current from this relation, the height controller inverts it, and the cases were changed to a measured set, 164 A and \SI{17.8}{\volt} at \SI{4.0}{\metre\per\minute}. A test now fails if a shipped case pairs a current and a wire feed more than \SI{15}{\percent} apart. The four sets of constants differ by about \SI{15}{\percent} in current, which is the uncertainty of the built-in values; they are for steel, and for other alloys the constants must be supplied.

\begin{table}[htbp]
\centering\small
\caption{Arc response for \SI{1.2}{\milli\metre} steel wire: the earlier assumptions, published data, and the current wire-melting relation. Extension \SI{12}{\milli\metre} unless stated.}
\label{tab:arc}
\begin{tabular}{@{}>{\raggedright\arraybackslash}p{4.6cm}lll@{}}
\toprule
 & Earlier assumption & Published data & Current relation \\
\midrule
$\mathrm{d}I/\mathrm{d}\,\mathrm{CTWD}$ at 140 A & \SI{-4}{\ampere\per\milli\metre} & $-1.8$ to \SI{-2.5}{\ampere\per\milli\metre} & \SI{-2.5}{\ampere\per\milli\metre} \\
Current at which the slope is \SI{-4}{\ampere\per\milli\metre} & any & 190 to 230 A & 192 A \\
Current drawn by \SI{4.8}{\metre\per\minute} & 150 A (input) & 172 to 196 A & 196 A \\
Wire feed at 24 measured points, RMS error & no model & 8 to \SI{26}{\percent} & \SI{8}{\percent} \\
Current at 4.0 and \SI{4.7}{\metre\per\minute}, \SI{13}{\milli\metre} & no model & 164, 190 A (measured) & 167, 189 A \\
\bottomrule
\end{tabular}
\end{table}

\paragraph{Measured current against CTWD} The slope was then compared with recorded waveforms \cite{holscher2022,holscher2021data}: short-circuit gas metal arc welding with a constant-voltage rectifier, \SI{1.2}{\milli\metre} G3Si1 wire at \SI{3.4}{\metre\per\minute}, M21 gas and S235 plate, with the CTWD ramped by the CNC program from 5 to \SI{30}{\milli\metre} over \SI{14}{\second}, sampled at \SI{50}{\kilo\hertz}. The CTWD in the files is the programmed value, not a measurement. The ramp labeled for training was used for one number only: the mean current at a CTWD of \SI{15}{\milli\metre} (\SI{147.5}{\ampere}), the shared set point of three models: the melting relation with its built-in constants and arc length (\SI{3}{\milli\metre}), anchored at that set point as in the co-simulation; the earlier \SI{-4}{\ampere\per\milli\metre} line; and a constant current. The relation was also run without anchoring, as an absolute prediction from the wire feed alone. Short circuits were detected as in the source (voltage below \SI{14}{\volt} for at least \SI{30}{\micro\second}; 1301 events on the held-out ramp), and current was averaged over the whole cycle and, separately, over the arc-burning phases, in \SI{0.2}{\second} windows. The relation describes the melting rate, so the full-cycle mean is the observable it represents. Every setting above was fixed before the held-out files were read.

\begin{figure}[htbp]
\centering
\IfFileExists{figures/holscher_ctwd.pdf}{\includegraphics[width=\textwidth]{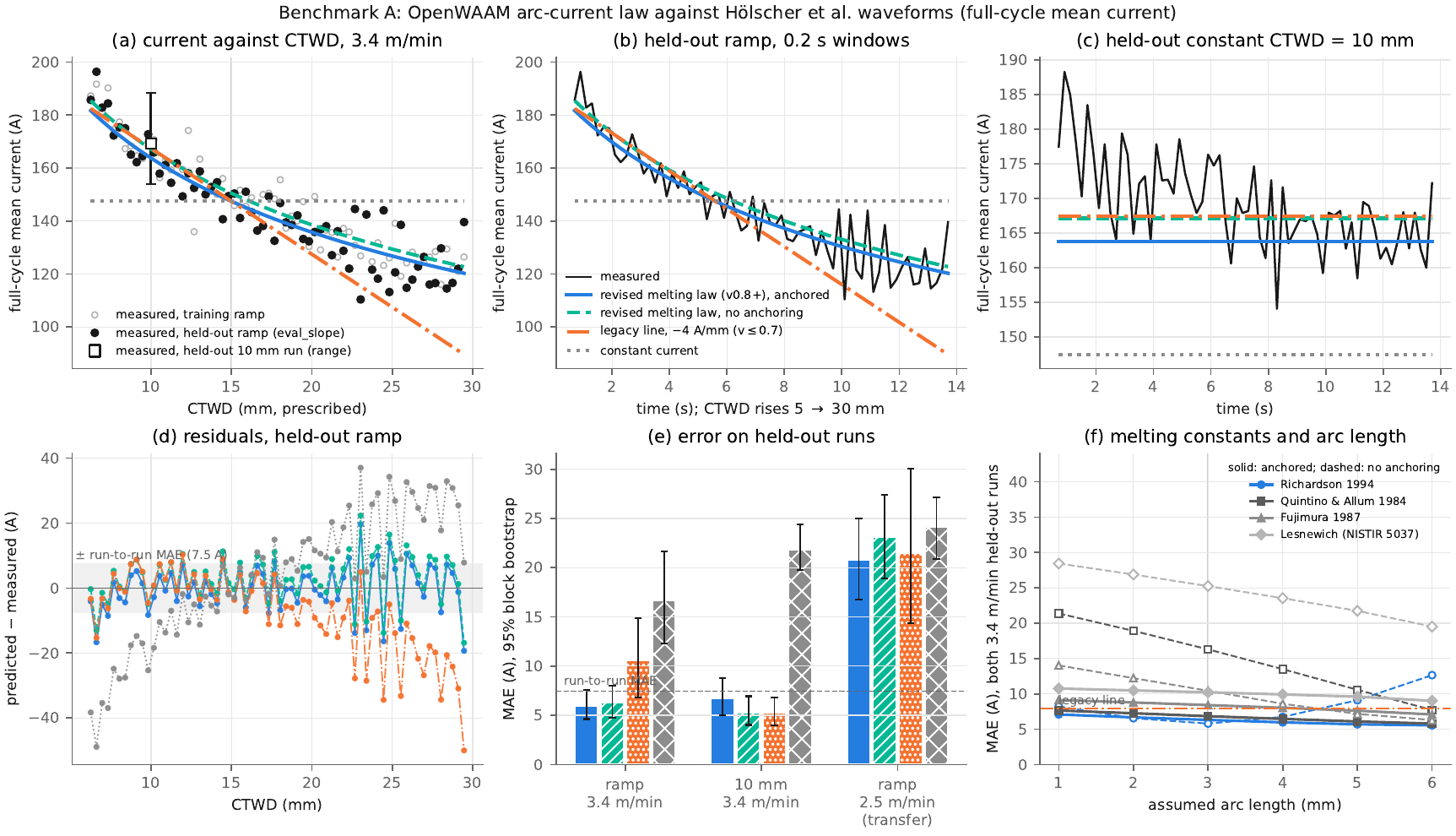}}{\fbox{\parbox{0.95\textwidth}{\centering Missing file \texttt{figures/holscher\_ctwd.pdf}.}}}
\caption{Arc current against CTWD, H\"olscher et al.\ \cite{holscher2021data}, full-cycle mean current in \SI{0.2}{\second} windows. (a) Current against programmed CTWD: training ramp, held-out repeat and held-out \SI{10}{\milli\metre} run, with the four models. (b, c) Held-out time histories. (d) Residuals on the held-out ramp; the gray band is the difference between the training ramp and its repeat. (e) Mean absolute error with \SI{95}{\percent} block-bootstrap intervals. (f) Error on both held-out \SI{3.4}{\metre\per\minute} runs against the assumed arc length, for four published sets of melting constants.}
\label{fig:holscher}
\end{figure}

On the held-out repeat of the ramp (Table~\ref{tab:holscher}, Fig.~\ref{fig:holscher}), the anchored relation has a mean absolute error of \SI{5.9}{\ampere} (\SI{95}{\percent} block-bootstrap interval 4.6--7.6), against 10.6 for the line and 16.7 for a constant current; the differences from both baselines exclude zero. Without anchoring, the relation predicts \SI{150.5}{\ampere} at the set point, \SI{2}{\percent} above the measured value, and has an error of \SI{6.3}{\ampere}. The measured slope over the ramp is \SI{-2.66}{\ampere\per\milli\metre} ($-3.18$ to $-2.14$), against \SI{-2.49}{\ampere\per\milli\metre} from the relation; in the 15--\SI{20}{\milli\metre} band, at a mean current of \SI{141}{\ampere}, the measured slope is \SI{-2.53}{\ampere\per\milli\metre}, close to the value stated in Section~\ref{sec:cosim} for \SI{140}{\ampere}. The relation is too shallow below \SI{10}{\milli\metre} ($-7.4$ measured against \SI{-4.8}{\ampere\per\milli\metre}), and the measured current stops falling above about \SI{25}{\milli\metre}. The window-to-window scatter is of the same size as the model error: the training ramp and its repeat differ by \SI{7.5}{\ampere} on the same windows. At a constant \SI{10}{\milli\metre} the ranking is reversed, and the line (\SI{5.2}{\ampere}) is slightly better than the anchored relation (\SI{6.7}{\ampere}, bias \SI{-5.5}{\ampere}), and the measured current drifts from 181 to \SI{163}{\ampere} in \SI{13}{\second} at a fixed CTWD, which no model here represents. At a wire feed of \SI{2.5}{\metre\per\minute} all models are 20 to \SI{24}{\ampere} too high and the measured slope is only \SI{-0.7}{\ampere\per\milli\metre}; the relation does not transfer to this feed, at which the source reports an unstable process. The arc-burning current is about \SI{20}{\ampere} below the unanchored prediction, as expected for a law of the mean current. With two of the four published sets of constants the anchored relation is worse than the old line (Fig.~\ref{fig:holscher}f); the built-in set, chosen earlier on other data, is the best of the four here.

\begin{table}[htbp]
\centering\small
\caption{Arc current against CTWD on held-out waveforms of H\"olscher et al.\ \cite{holscher2021data}: mean absolute error (A) of the full-cycle mean current in \SI{0.2}{\second} windows, with \SI{95}{\percent} block-bootstrap intervals (\SI{1}{\second} blocks). The reference current was taken from the training ramp only.}
\label{tab:holscher}
\begin{tabular}{@{}>{\raggedright\arraybackslash}p{3.2cm}llll@{}}
\toprule
Run & Relation, anchored & Relation, absolute & Line, \SI{-4}{\ampere\per\milli\metre} & Constant \\
\midrule
Ramp 5--\SI{30}{\milli\metre}, \SI{3.4}{\metre\per\minute} & 5.9 (4.6--7.6) & 6.3 (4.8--8.0) & 10.6 (6.8--14.9) & 16.7 (12.3--21.7) \\
\SI{10}{\milli\metre} constant, \SI{3.4}{\metre\per\minute} & 6.7 (5.0--8.8) & 5.3 (4.0--6.9) & 5.2 (4.0--6.8) & 21.8 (19.8--24.4) \\
Ramp, \SI{2.5}{\metre\per\minute} (transfer) & 20.8 (16.8--25.0) & 23.1 (18.9--27.4) & 21.5 (14.4--30.1) & 24.2 (20.9--27.2) \\
Slope on the ramp (\si{\ampere\per\milli\metre}); measured $-2.66$ ($-3.18$ to $-2.14$) & $-2.49$ & $-2.54$ & $-4.00$ & 0 \\
\bottomrule
\end{tabular}
\end{table}

\paragraph{Dynamic response} The relation is instantaneous and holds the arc length constant. Ushio and Mao \cite{ushio1997} oscillated the torch vertically at 1.5--\SI{8}{\hertz} in short-circuit welding (\SI{1.2}{\milli\metre} wire, \SI{5.2}{\metre\per\minute}, about \SI{195}{\ampere}, \SI{20}{\milli\metre} torch height) and report the gain and phase of the current; we digitized their figure (uncertainty about $\pm$\SI{4}{\ampere\per\milli\metre} and $\pm$\ang{4}). The relation predicts the mean current of that process (\SI{189}{\ampere}) but a gain of \SI{3.2}{\ampere\per\milli\metre} at every frequency and a current in antiphase with the torch height. In Ar+\SI{20}{\percent}CO$_2$ the measured gain is 32 to \SI{49}{\ampere\per\milli\metre}, 10 to 15 times larger, and the current leads the antiphase by \ang{37} to \ang{75} (Fig.~\siref{fig:si-ushio}). Within a fraction of a second a change of torch height changes the arc length rather than the electrode extension, and the constant-voltage source responds with a large change of current. An instantaneous law with a constant arc length cannot reproduce either the gain or the phase. The quasi-static slope, which the relation does reproduce, holds only for slower changes. The oscillation is vertical, so its gain is not the amplitude of the ripple from a lateral weave (Section~\ref{sec:demo-cosim}).

An optional dynamic arc model treats the electrode extension as a state that changes at the wire feed minus the melting rate, and the current follows the circuit $L_\mathrm{c}\,\mathrm{d}I/\mathrm{d}t = U_s - (K_s+R_c+R_e)I - (u_{a0}+R_aI+E_aL_a)$, with source slope $K_s$, cable and electrode resistances $R_c$ and $R_e$, and arc length $L_a$. For short-circuit transfer the arc voltage is averaged over the fraction of time the arc is burning, which rises as the arc shortens. The constants are the open-arc values listed by Ushio and Mao (their Table~2, which they did not fit to their measurements), except for the sign of the arc resistance, which in their form makes this circuit unstable, and a hot-wire resistivity of \SI{0.6}{\micro\ohm\metre}, which is assumed. The source voltage is set so that the steady state is the anchored operating point. The averaged short-circuit form gives 14 to \SI{28}{\ampere\per\milli\metre}, with the current leading the antiphase below about \SI{4}{\hertz}; the mean absolute error falls from 39 to \SI{19}{\ampere\per\milli\metre} in gain and from \ang{49} to \ang{28} in phase (Fig.~\siref{fig:si-ushio}). The gain is still 1.2 to 3 times too low, and above \SI{4}{\hertz} the current lags where the measurement leads. The dynamic arc is thus a partial result, from a model added after the data had been seen. On the H\"olscher ramp the dynamic model gives \SI{6.9}{\ampere} against \SI{5.9}{\ampere} for the quasi-static relation, which therefore remains the default in the co-simulation.

\subsection{Robot dynamics and programs}\label{sec:val-robot}
We found no published measurement of the stiffness, vibration or tracking of the IRB 2600, so the arm model can only be compared with the manufacturer's specification \cite{abbirb2600} (Table~\siref{tab:robot}, Fig.~\siref{fig:robot}). Geometry, speeds and the vertical force on the foundation agree; the mass agrees because the link density was chosen to give it. Two entries of the model were wrong and were corrected: the range of axis 3 was \ang{25} short, and the torque limit of axis 1 was about twice the torque that the real arm exerts on its foundation. On a straight \SI{0.96}{\metre} line at \SI{1.6}{\metre\per\second} with the rated \SI{12}{\kilogram} load, the path deviation at accelerations of 5 to \SI{10}{\metre\per\second\squared} is 0.21 to \SI{0.60}{\milli\metre}, of the order of the specified path accuracy, but the arm settles four to six times slower than specified, and above about \SI{10}{\metre\per\second\squared} the error grows to millimeters, so the servo and gearbox values are too soft for fast moves. At welding speed the only data we found are for a sibling arm, an IRB 1600, with a bidirectional repeatability of roughly 40 to \SI{130}{\micro\metre} \cite{slamani2012backlash}. A gearbox gap and dry friction set on that comparison give \SI{92}{\micro\metre} on the same kind of test, where the model without lost motion gave \SI{7}{\micro\metre}. These values come from another arm, so this is a fit and not a prediction; with them the RMS tool-tip error in the weave of Section~\ref{sec:demo-cosim} rises from 0.057 to \SI{0.077}{\milli\metre} and the bead is unchanged within \SI{0.1}{\milli\metre}.

No controller or offline-programming system was available, so the exported programs were checked as text (\code{examples/validation\_programs}): each RAPID module and G-code file was read back and tested for syntax and argument order against ABB's manual \cite{abbarc}, for the order of arc instructions, for undeclared names, and for whether the program reproduces the planned path. Four faults were found and corrected: the travel speed was written into an argument the controller uses only in step-wise execution; tool, work object, seam and weld data were used without being declared; the axis configuration of every target was fixed at zero; and a RAPID module was written for non-ABB arms. All programs of the shipped cases now pass the check. Whether a module loads and runs on a controller has not been tested (Section~\siref{si:val-robot}).

\subsection{Distortion of a multi-bead block}\label{sec:val-block}
The along-bead option, which reproduced \SI{75}{\percent} of the bow of the four-layer wall, was then tested on a geometry other than a straight wall. For this test we extended the inherent-strain model so that the shrinkage direction can differ from element to element, the deposit can be activated bead by bead, and any set of nodes can be clamped, with or without release. The test is the experiment of Li et al.\ \cite{li2021}: an \SI{80}{\milli\metre} square of H13 tool steel, three layers of \SI{4.9}{\milli\metre}, on a $150\times150\times8$ mm Q345 plate held along one edge, deposited in four patterns: a raster in sequence, a raster alternating from both sides, square rings from the inside out, and from the outside in. They measured the rise of the free end with the plate in its fixture, and the flatness $F$ of the released plate, the summed distance of 36 points from their best-fit plane. The plastic strain of the plate came from a thermal run of each pattern; nothing was adjusted for the first two model rows of Table~\ref{tab:block}.

\begin{figure}[htbp]
\centering
\includegraphics[width=\textwidth]{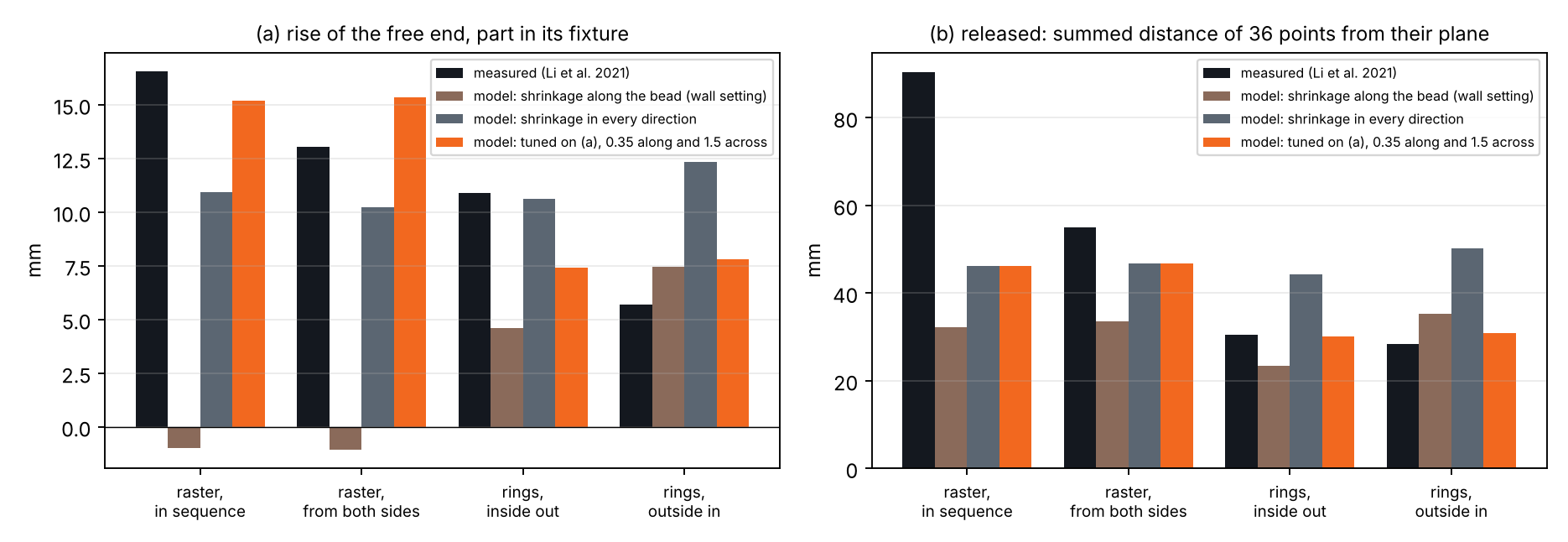}
\caption{A square block deposited in four patterns on a plate held at one edge \cite{li2021}: measurements and the inherent-strain model with three choices of shrinkage. (a) Rise of the free end, plate in its fixture. (b) Flatness of the released plate, which was not used in the fit.}
\label{fig:block}
\end{figure}

Neither unfitted setting reproduced the measurements (Fig.~\ref{fig:block}). With shrinkage along the bead, the setting chosen on the wall, the predicted rise for the rasters has the wrong sign: their beads run parallel to the clamped edge, so the model predicts almost no rise where \SI{16.6}{\milli\metre} was measured. What lifts the free end there is shrinkage across the beads, which that setting omits. With shrinkage in every direction the magnitude is right, 10 to \SI{12}{\milli\metre}, but it is the same for all four patterns, whereas the measurements span a factor of three, and the best pattern is ranked worst.

Two numbers were then fitted to the four free-end values: the fractions of the thermal shrinkage applied along the bead and across it. With 0.35 along and 1.5 across, the free end is within 8 to \SI{37}{\percent} for the four patterns, and $F$, which was not fitted, is 46, 47, 30 and \SI{31}{\milli\metre} against 90, 55, 31 and \SI{28}{\milli\metre}. After the fit, the two rasters still receive nearly the same answer, as do the two ring patterns, because the order of the passes is not in the model, and bead-by-bead activation does not supply it. The fitted setting also does not transfer: on the wall of Section~\ref{sec:val-wall} it gives \SI{1.2}{\milli\metre} of the \SI{3.4}{\milli\metre} bow, where the setting chosen on that wall gives 2.6. There are thus two calibrated settings, one for a single-bead wall and one for a multi-bead block, each adequate on the experiment it was set on and poor on the other. We found no single setting that fits both, and for a part with thin walls and solid sections neither can be trusted beyond the order of magnitude. Ranking deposition patterns by distortion requires a model that follows the stress through the thermal history.

The comparison has weaknesses of its own. The thermal model used the properties of ER70S-6 for both steels and gives 770 to \SI{880}{\celsius} at the underside, where the thermocouples of \cite{li2021} peak near \SI{600}{\celsius}; H13 transforms to martensite on cooling, which is not modeled; and the depth of the fixture and the free-end values of the two ring patterns were read from figures.

\begin{table}[htbp]
\centering\small
\caption{Rise of the free end (mm) of the plate of Li et al.\ \cite{li2021} for four deposition patterns, and the bow of the straight wall of Section~\ref{sec:val-wall}, for three choices of the fractions of thermal shrinkage applied along and across the bead.}
\label{tab:block}
\begin{tabular}{lrrrrr}
\toprule
 & Raster, & Raster, & Rings, & Rings, & Wall \\
Along, across & in sequence & both sides & inside out & outside in & bow \\
\midrule
Measured & 16.6 & 13.0 & 10.9 & 5.7 & 3.4 \\
1, 0 (set on the wall) & $-0.9$ & $-1.0$ & 4.6 & 7.6 & 2.6 \\
1, 1 & 10.9 & 10.2 & 10.6 & 12.4 & 1.6 \\
0.35, 1.5 (fitted to the four patterns) & 15.2 & 15.3 & 7.4 & 7.8 & 1.2 \\
\bottomrule
\end{tabular}
\end{table}

\FloatBarrier
\section{Demonstrations}\label{sec:demos}
Two demonstrations are given here; four more (a parameter search on the impeller, four parts entered by different routes, one part in five alloys and a space frame) and a cost model are in Section~\siref{si:results}. None of the six has been compared with a build. Three of the four further demonstrations in the SI (the four parts, the five-alloy sweep and the space frame) were run at \SI{140}{\ampere}, before the wire-melting relation was added (Section~\siref{si:results}). The two demonstrations here differ from the current defaults in two respects. The co-simulated weave of Section~\ref{sec:demo-cosim} uses the measured process set and the arc relation of Section~\ref{sec:val-arc}, but the earlier mushy-zone settings ($S_c=0.95$, $C=10^7$; Section~\ref{sec:val-bead}), which its case file retains. The impeller of Section~\ref{sec:demo-impeller} was scored with the earlier defect rules, so its defect map uses the voxel-center lack-of-fusion rule and includes fast freezing as a porosity mark; with the current rules the marked shares would be no higher, but they have not been recomputed.

The impeller uses 18 V, arc efficiency 0.75, \SI{1.2}{\milli\metre} wire fed at \SI{60}{\milli\metre\per\second}, a travel speed of \SI{6}{\milli\metre\per\second}, and the current that the wire-melting relation gives for this wire feed, \SI{157}{\ampere} (\SI{2120}{\watt}, \SI{353}{\joule\per\milli\metre}). The constants of that relation are for steel wire; they are used for Ti-6Al-4V, Inconel 718 and 316L as an approximation, so the current, and with it the heat input, is uncertain for those alloys. The wire feed and travel speed give a bead \SI{7.6}{\milli\metre} wide and \SI{2.2}{\milli\metre} high, a step-over of \SI{5.6}{\milli\metre} and a layer height of \SI{1.97}{\milli\metre}. The arm is the IRB 2600 and the interpass limit is \SI{200}{\celsius}. Scripts for every study are in the repository's \code{examples} folder.

\subsection{Co-simulation of a weaved bead with the flexible arm}\label{sec:demo-cosim}
\begin{figure}[htbp]
\centering
\includegraphics[width=0.95\textwidth]{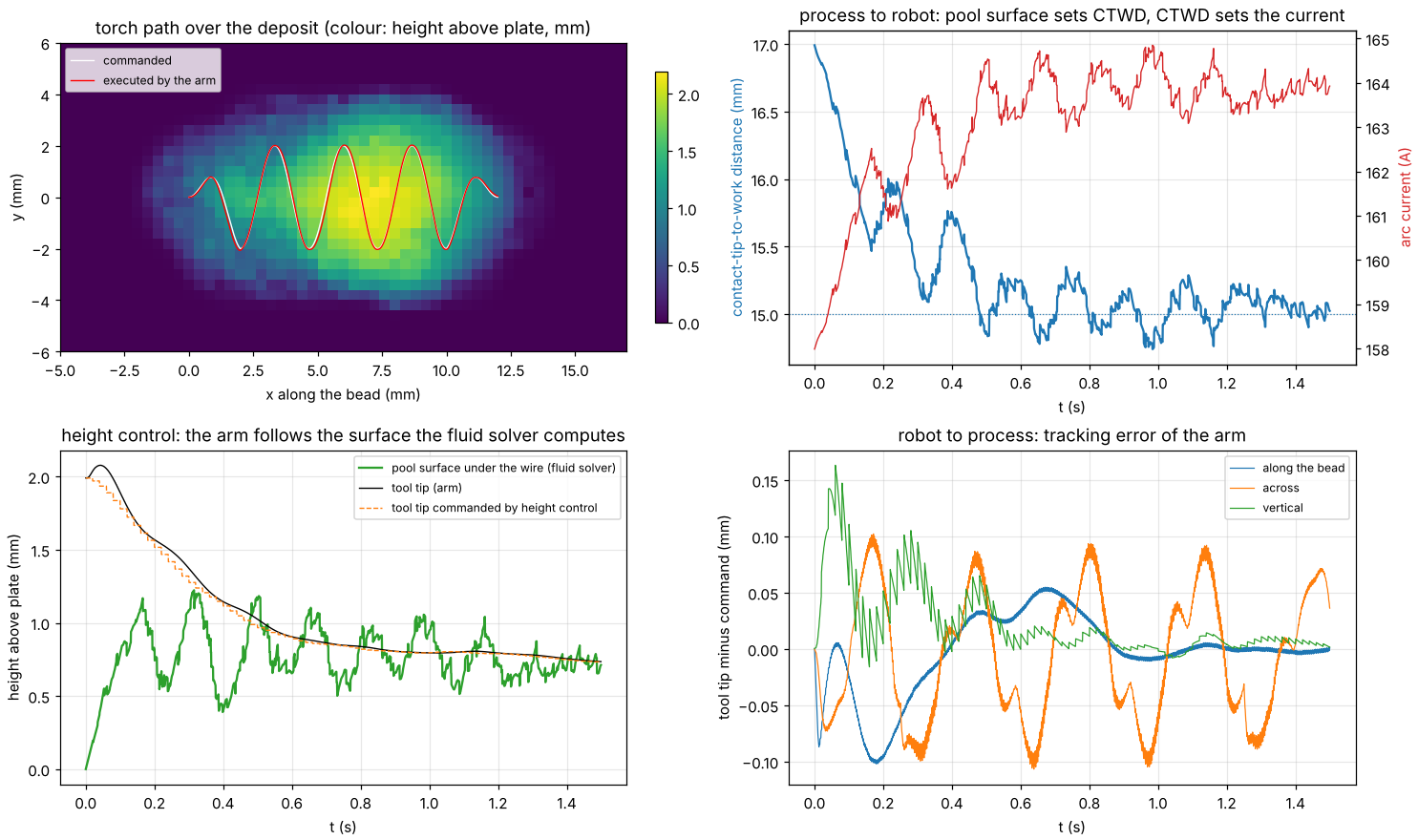}
\caption{Two-way co-simulation of a weaved bead. Top left: commanded and executed torch path over the deposit. Top right: contact-tip-to-work distance computed from the pool surface, and the arc current it produces. Bottom left: the height controller brings the tool down to follow the surface under the wire. Bottom right: tracking error of the flexible arm.}
\label{fig:cosim}
\end{figure}

For the coupled case a \SI{2}{\milli\metre}, \SI{3}{\hertz} weave is deposited with the flexible arm (\SI{0.4}{\milli\metre} cells, \SI{1.5}{\second}). Table~\ref{tab:cosim} and Fig.~\ref{fig:cosim} compare it with an uncoupled reference in which an ideal torch follows the commanded path at constant current. The arm tracks the weave within \SI{0.17}{\milli\metre}, and at this speed its dynamics barely affect the bead. The height controller has a larger effect. The tool is planned at the expected bead top, but the surface under the wire is at the front of the pool and lower, so the CTWD is \SI{16.3}{\milli\metre} instead of the \SI{15}{\milli\metre} set point (\SI{17}{\milli\metre} at the bare plate, where the current starts at 158 A), and the controller lowers the tool by \SI{1.3}{\milli\metre} to restore both. The current then ripples by $\pm$\SI{0.4}{\ampere} (one standard deviation) at twice the weave frequency as the wire crosses the crown of the bead. A simulation that prescribes the torch path and the current cannot produce these effects. The size of the ripple, however, rests on the instantaneous arc relation, which matches measured current along a slow change of torch height but is 10 to 15 times too weak for oscillations at 1.5 to \SI{8}{\hertz} (Section~\ref{sec:val-arc}); at \SI{6}{\hertz} the real ripple is likely several amperes.

\begin{table}[htbp]
\centering\small
\caption{Weaved bead with and without co-simulation of the flexible arm, with the wire-melting relation of Section~\ref{sec:val-arc} and the gear lost motion of Section~\ref{sec:val-robot} (164 A, \SI{17.8}{\volt}, \SI{4.0}{\metre\per\minute}). Values after start-up are means and standard deviations over the last \SI{0.6}{\second}.}
\label{tab:cosim}
\begin{tabular}{lll}
\toprule
 & Uncoupled & Two-way co-simulation \\
\midrule
CTWD after start-up & \SI{16.3}{\milli\metre}, never corrected & \SI{15.0}{\milli\metre} $\pm$ \SI{0.11}{\milli\metre} \\
Arc current & 164 A, constant & from 158 A to 164 A $\pm$ 0.4 A \\
Tool height & fixed & lowered by \SI{1.3}{\milli\metre} \\
Tool-tip error & 0 & up to \SI{0.17}{\milli\metre}, \SI{0.08}{\milli\metre} RMS \\
Bead height / width & 1.97 / \SI{7.82}{\milli\metre} & 1.97 / \SI{7.94}{\milli\metre} \\
\bottomrule
\end{tabular}
\end{table}

\subsection{An impeller in three alloys}\label{sec:demo-impeller}
\begin{figure}[htbp]
\centering
\includegraphics[width=0.62\textwidth]{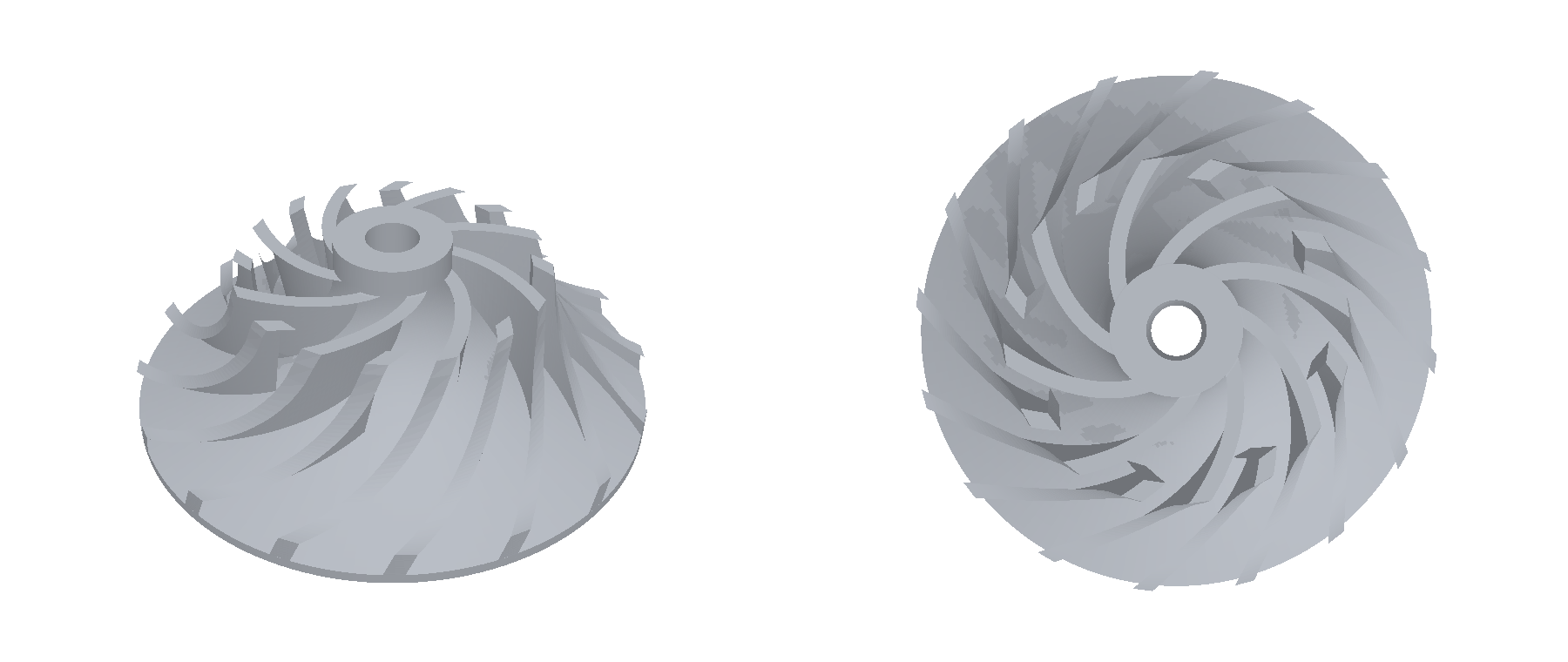}\\[2pt]
\includegraphics[width=0.98\textwidth]{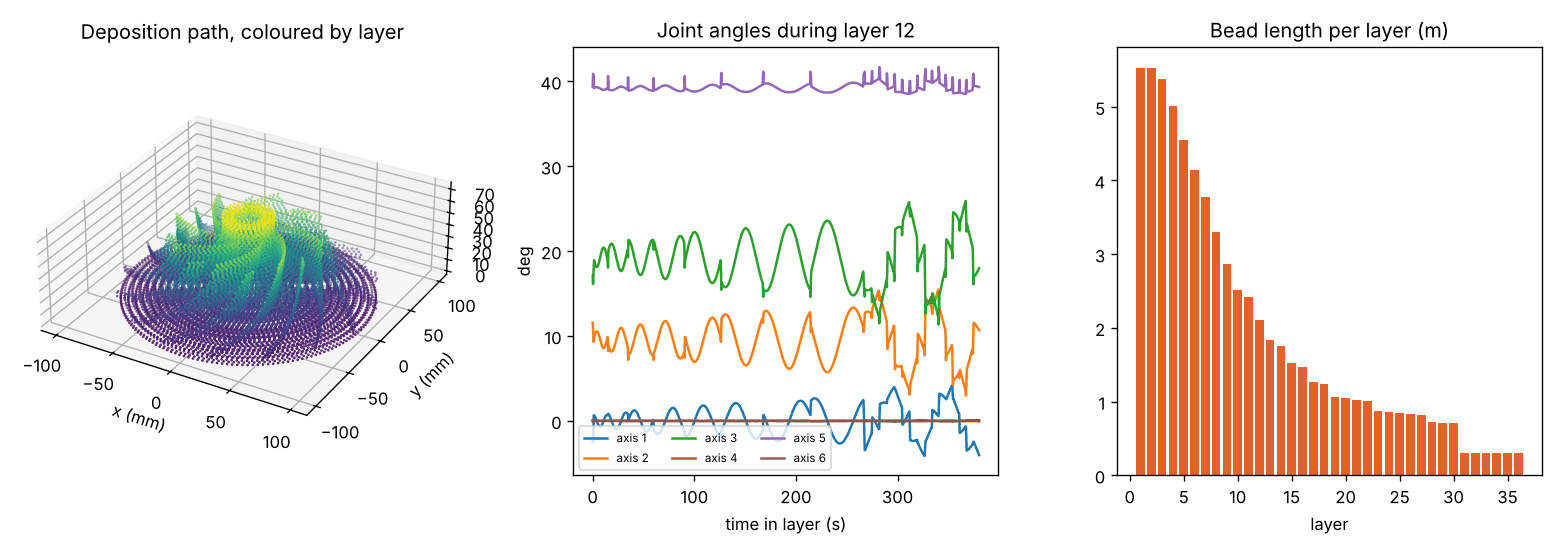}
\caption{Impeller. Top: the parametric model. Bottom: the deposition path colored by layer; joint angles of the IRB 2600 during layer 12 (hub rings up to about \SI{280}{\second}, then the blades); bead length per layer.}
\label{fig:impeller}
\end{figure}

The part is a centrifugal compressor wheel, \SI{200}{\milli\metre} in diameter and \SI{71}{\milli\metre} high, with sixteen backswept blades one bead thick (Fig.~\ref{fig:impeller}). Each of the 36 layers is a set of concentric rings that fill the hub, followed by one bead per blade. Hub and shroud both narrow with height, so every layer rests on the one below, and the only overhang is the blade lean. The plan has \SI{68.5}{\metre} of bead and \SI{760}{\centi\metre\cubed} of wire for a \SI{718}{\centi\metre\cubed} model. All 83\,874 path points are reachable; the closest approach to a joint limit is \ang{46} and the highest joint speed is \SI{5}{\percent} of its limit.

\begin{figure}[htbp]
\centering
\includegraphics[width=0.9\textwidth]{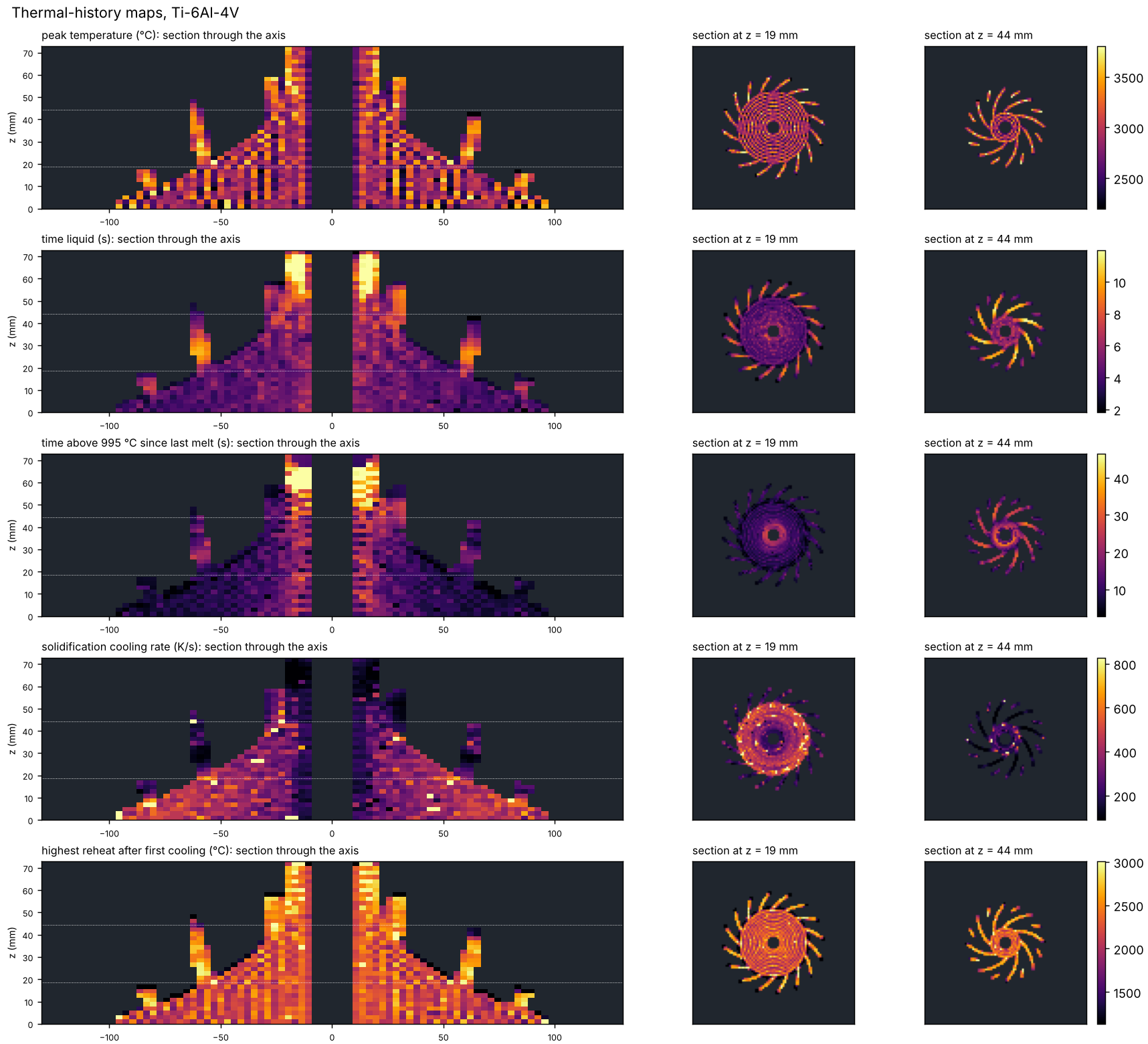}
\caption{Thermal-history maps of the impeller in Ti-6Al-4V at the starting settings (\SI{3}{\milli\metre} voxels), on a section through the axis and on two horizontal sections. From top: peak temperature; time above the liquidus; time above the $\beta$ transus since the last melting; cooling rate below the solidus; highest reheat after first cooling. The hub top and the blade tips, where heat has the least metal to flow into, stay liquid longest and spend longest above the transus. Absolute peak temperatures in the pool are not physical (Section~\ref{sec:partscale}).}
\label{fig:maps}
\end{figure}

In Ti-6Al-4V on \SI{2.5}{\milli\metre} voxels, the simulated build takes 4 h 27 min, of which 3 h 10 min is arc time and 1 h 4 min is waiting for the interpass limit, and uses \SI{6.7}{\kilo\watt\hour} of arc energy. The thermal history shows two effects that a bead-scale or robot-only model cannot give. First, the wait needed before a layer is not constant: it ranges from zero to about \SI{155}{\second}, and the mean temperature of the part just before a layer starts falls from 130--\SI{190}{\celsius} in the first dozen layers to about \SI{85}{\celsius} at the last, as the hub narrows and the blades, with their large surface area, make up a growing share of each layer. Second, while the blades cool quickly between layers, a point in the hub core is reheated above \SI{500}{\celsius} some twenty times after it is deposited, by neighboring rings and by the layers above (Fig.~\ref{fig:maps}).

\begin{figure}[htbp]
\centering
\includegraphics[width=\textwidth]{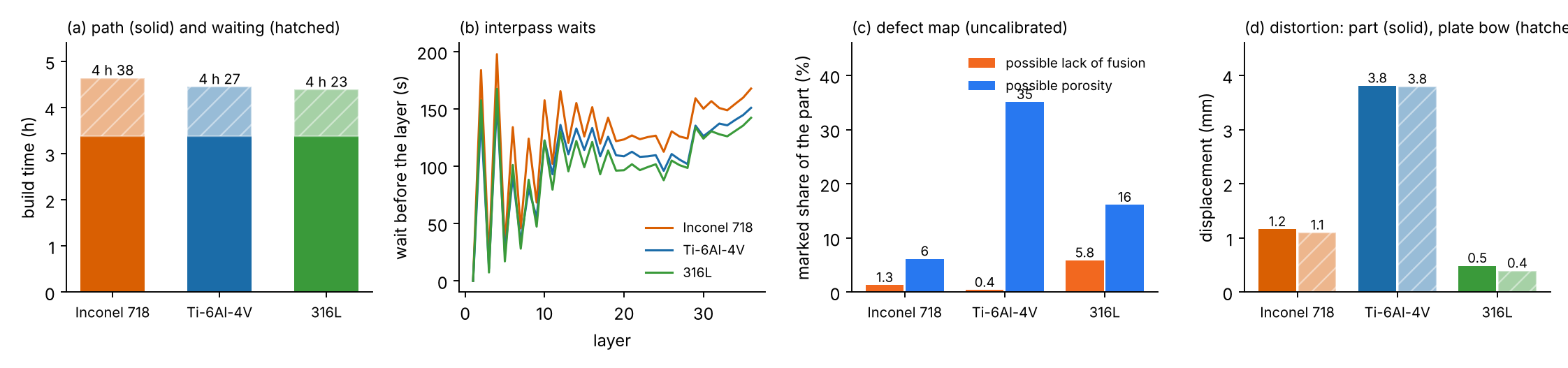}
\caption{The impeller in three alloys. (a) Build time. (b) Wait before each layer. (c) Share of the part marked on the defect map (earlier rules). (d) Exploratory distortion estimate after release.}
\label{fig:three}
\end{figure}

\begin{figure}[htbp]
\centering
\includegraphics[width=\textwidth]{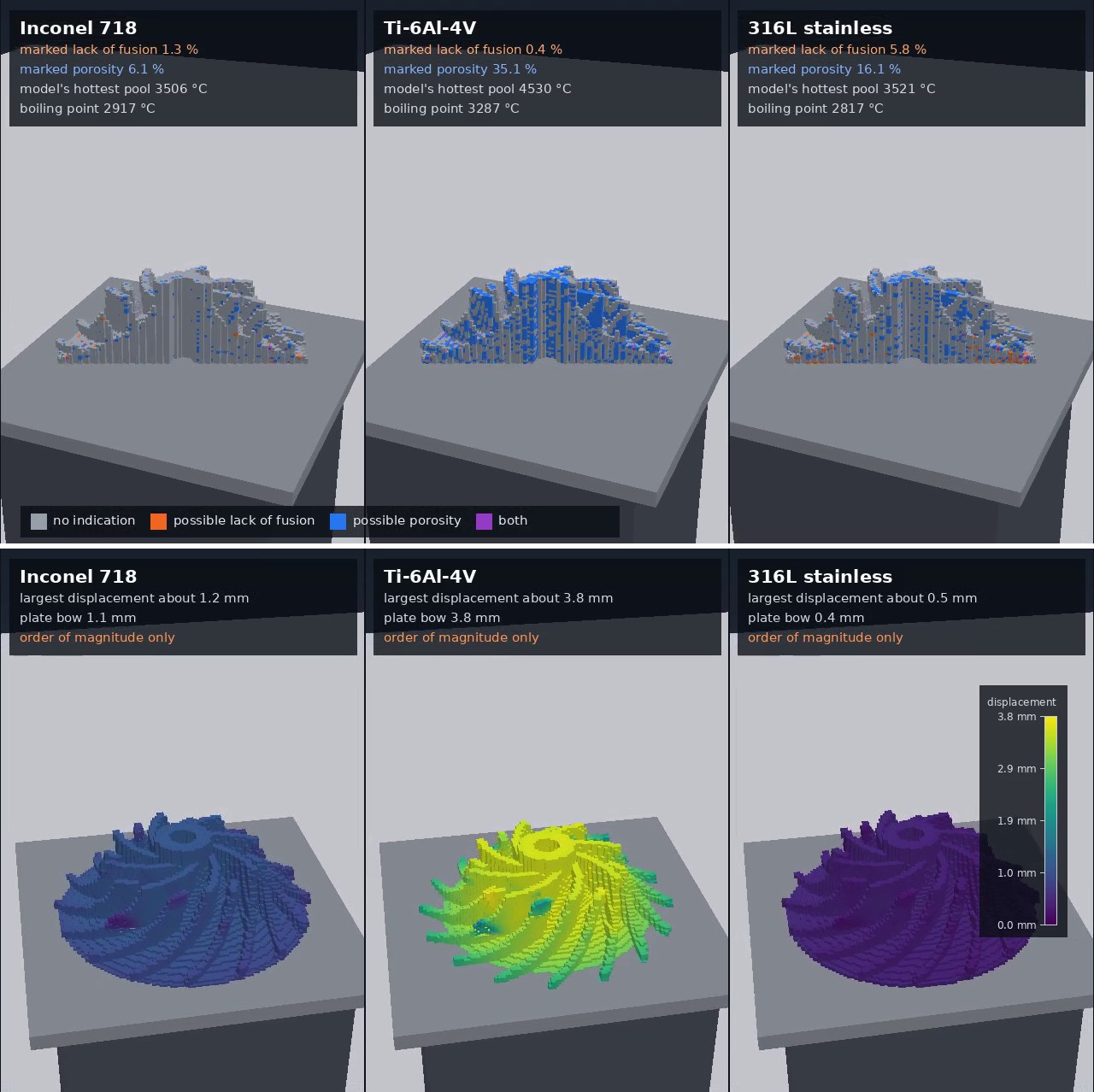}
\caption{Frames of the animation of the three builds. Top: the defect maps (earlier rules), cut open to the axis (gray, no indicator triggered; orange, possible lack of fusion; blue, possible porosity). Bottom: displacement after release on one color scale, magnified 3.2 times.}
\label{fig:threemaps}
\end{figure}

We then kept the toolpath and all settings and changed only the alloy, to Inconel 718 and to 316L stainless steel; each build ends with the defect map and the distortion estimate (Table~\ref{tab:three}, Figs.~\ref{fig:three} and~\ref{fig:threemaps}). The three builds spend the same time on the path and differ in waiting: Inconel 718 waits a quarter longer than 316L. This comparison rests on the thermal model, the most tested part of the package, which has been compared with measurements only on steel walls (Sections~\ref{sec:val-wall} and~\ref{sec:val-pioneer}). The impeller used the default fixture coefficient ($h_\mathrm{base}=\SI{200}{\watt\per\metre\squared\per\kelvin}$), which has not been compared with a measurement and which dominates the plate-temperature error in Table~\ref{tab:budget}, so only the relative differences between alloys should be read. The other rows of the table are less reliable. The part-scale pool exceeds the boiling point in all three alloys, which is not physical (Section~\ref{sec:partscale}), and nearly all porosity marks come from the vaporization rule; their ranking reflects how far each pool overheats in the model and is not a ranking of porosity. The lack-of-fusion marks are most frequent in 316L, which has the smallest pool; the direction is plausible, but the percentages are not defect fractions.

The displacements in Table~\ref{tab:three} are exploratory: the inherent-strain settings were calibrated on steel walls (Sections~\ref{sec:val-wall} and~\ref{sec:val-block}) and are applied here to a part with thin blades and a solid hub, for which neither calibrated setting can be trusted beyond the order of magnitude. The distortion follows the yield strain of each alloy, because the inherent strain is capped at yield, with titanium highest and 316L lowest. The mechanical grid is \SI{7.5}{\milli\metre}, coarser than the one-bead blades: about \SI{2}{\percent} of its elements never share a face with the part and are excluded, and single elements in the blades give stray displacements of up to \SI{23}{\milli\metre}, which are also excluded from the table. We have not quantified how much these exclusions change the reported values.

\begin{table}[htbp]
\centering\small
\caption{The impeller on one toolpath in three alloys (\SI{157}{\ampere} from the wire-melting relation for steel wire, \SI{18}{\volt}, \SI{6}{\milli\metre\per\second}, \SI{200}{\celsius} interpass limit, \SI{2.5}{\milli\metre} voxels), computed with the earlier defect-map rules. The marked shares are not defect fractions. The displacements are exploratory, use settings calibrated on steel walls, and exclude single elements with stray displacements of up to \SI{23}{\milli\metre}. The hottest pool in the model is 3510, 4530 and \SI{3520}{\celsius} against boiling points of 2920, 3290 and \SI{2820}{\celsius}, which is not physical. Ti-6Al-4V masses use a density of \SI{4200}{\kilo\gram\per\metre\cubed} and are about \SI{5}{\percent} low (Section~\siref{si:materials}).}\label{tab:three}
\begin{tabular}{lrrr}
\toprule
 & Inconel 718 & Ti-6Al-4V & 316L \\
\midrule
Build time & 4 h 38 min & 4 h 27 min & 4 h 23 min \\
of which waiting for the interpass limit & 1 h 16 min & 1 h 4 min & 1 h 0 min \\
Wire (kg) & 6.2 & 3.2 & 5.5 \\
Mean pool, length $\times$ width (mm) & $15.6\times9.4$ & $15.6\times9.6$ & $13.5\times8.3$ \\
Marked as possible lack of fusion (\si{\percent}) & 1.3 & 0.4 & 5.8 \\
Marked as possible porosity (\si{\percent}) & 6 & 35 & 16 \\
Largest displacement in the part (mm) & 1.2 & 3.8 & 0.5 \\
Bow of the plate (mm) & 1.1 & 3.8 & 0.4 \\
\bottomrule
\end{tabular}
\end{table}

\FloatBarrier
\section{Discussion}\label{sec:limits}
\paragraph{Effects of coupling robot motion and thermal history} Two results in this paper depend on having the models in one code. The CTWD offset and the current ripple of Section~\ref{sec:demo-cosim} require a pool surface and an arm in the same simulation. The interpass waits of the impeller, the cooling of the part as a whole through the build, and the number of reheats in the hub require a thermal model that follows the actual sequence and timing of the robot. Each calculation is straightforward on its own; with the models in separate programs, however, each requires geometry and timing data to be moved between them by hand.

\paragraph{Error budget} The PIONEER comparison gives a first error budget for a coupled WAAM thermal simulation (Table~\ref{tab:budget}). At the thermocouple position we used, the heat lost to the fixture changed the mean absolute error of the plate temperature by \SI{57}{\kelvin}, arc efficiency by 10 to \SI{18}{\kelvin}, and the recorded robot timing by \SI{2}{\kelvin} or less. On these walls the fixture coefficient and the arc efficiency therefore had to be fitted, while replaying recorded robot timing is a second-order correction. This ranking needs to be confirmed at the thermocouple position reported by Tannous et al.\ \cite{tannous2026}.

\paragraph{Validation status} All process comparisons in Table~\ref{tab:valsummary} are for one material, steel. The clearest failure is the radiograph comparison, in which the defect map did not identify the two walls rejected for porosity under either set of its rules, because porosity from gas and shielding is not in the thermal history. Its porosity marks should therefore not be used to predict porosity, and its lack-of-fusion marks only to compare settings on one grid. Apart from the distortion of one multi-bead block, nothing at part scale beyond straight walls has been compared with a build.

\paragraph{Current scope of use} On the present evidence the package can be used:
\begin{itemize}
\item to compare process timing, interpass waits and thermal histories between settings, toolpaths and alloys on one grid;
\item to plan beads and robot motion for planar layers, check reach and joint speed, and export programs for checking in a robot-programming environment;
\item to study the sensitivity of one quantity to another, such as plate temperature to fixture heat loss or CTWD to arm tracking.
\end{itemize}
It cannot yet be used:
\begin{itemize}
\item to predict defect fractions, porosity or microstructure;
\item to predict distortion beyond the order of magnitude, or to rank deposition patterns by distortion, for any part other than the wall and the block on which it was calibrated;
\item to predict absolute pool temperatures, penetration or the dynamic arc response;
\item to run exported programs on a controller without further checks.
\end{itemize}

\paragraph{Limitations by model} \emph{Melt pool:} there is no plasma jet, so penetration is under-predicted; the arc radii, contact angle, droplet superheat and mushy-zone settings are inputs, and the last were chosen on one bead; bead widths are too large and may depend on the grid; properties are constant in each phase; and a large share of the fed metal passes through the fragment-recycling step at practical resolutions. \emph{Part scale:} the effective liquid conductivity is an input; without evaporative cooling the peak pool temperatures are not physical; the heat source appears too concentrated where lack of fusion and overheating are flagged together; the indicators are uncalibrated and depend on voxel size; the heat lost to the fixture must be measured or fitted for each fixture; and no microstructure or porosity model is included. \emph{Distortion:} there are two calibrated settings, one for a single-bead wall and one for a multi-bead block, neither of which fits the other's experiment; the model has no strain hardening and does not represent the order of the passes. \emph{Robot and arc:} link inertias, gearbox stiffness, friction, servo gains and all torque limits but one are estimates, and Section~\siref{si:drive} lists what would have to be measured; the model settles too slowly and fails above about \SI{10}{\metre\per\second\squared}; its lost motion at welding speed is borrowed from another arm, and its tracking of a weave has not been compared with a measurement; the wire-melting constants are literature values for steel, and the arc response is instantaneous by default and fails at a lower wire feed. The planner produces only planar layers for a vertical torch on a fixed table, which is why the printability check flags the elbow and the space frame of Section~\siref{si:results}; and torch--part collision was checked for a wall but not for the impeller.

\paragraph{Outlook} These limits suggest the following order of work: the PIONEER thermal comparison repeated at the thermocouple position reported by Tannous et al.\ \cite{tannous2026}; a short-circuit arc model resolved in time, with the inductance and droplet bridge identified on a recorded waveform, to close the remaining gap to \cite{ushio1997}; a laser-tracker or accelerometer record of a weave on a real arm; an exported program loaded and run on a controller or in an offline-programming system; bead cross-sections over a wider range of settings, with a grid study, to put the mushy-zone setting on firmer ground; evaporative cooling or a temperature cap at part scale; a transient thermo-mechanical model, or an inherent strain that depends on the local thermal history, so that distortion can be predicted for parts that are neither a single wall nor a block and responds to dwell; a test of the interlayer-temperature bead scaling on walls of other alloys and processes; thermocouple, section and radiograph data from real parts to calibrate the indicator thresholds, with porosity from gas and shielding treated separately from the thermal history; identification of the arm's drive parameters; and then a positioner and non-planar slicing in the planner.

\section{Conclusions}
\ow{} joins a free-surface melt-pool solver, a part-scale thermal and inherent-strain model and a robot planner with arm dynamics in one open-source package, with a common description of process, material, toolpath and time. The numerical methods pass analytic and conservation tests that ship with the code. Of fifteen comparisons, with eight published studies and with a manufacturer's specification and manual, two passed a blind test: plate temperatures of a four-layer steel wall within \SI{14}{\kelvin}, and the mean arc current along a held-out torch-height ramp with a mean absolute error of \SI{5.9}{\ampere} at one wire feed. On thirty-two-layer walls, heat loss to the fixture changed the mean plate-temperature error by \SI{57}{\kelvin} and recorded robot timing by \SI{2}{\kelvin} or less, a ranking that still has to be confirmed at the thermocouple position reported by Tannous et al.\ \cite{tannous2026}. The defect indicators did not identify the walls rejected on radiographs, distortion was matched in magnitude only after calibration on each geometry, and the model could not rank the deposition patterns of a block. An impeller simulated in three alloys on one toolpath shows how interpass waits differ between alloys. In its present state, \ow{} is suited to comparative studies of process timing and thermal history in steel; predicting defects and distortion in complex parts requires further calibration and validation.

\section*{Software and data availability}
\ow{} is available under the MIT license at \url{https://github.com/BaratiLab/openwaam}, with documentation at \url{https://baratilab.github.io/openwaam/}. The results in this paper were produced with successive releases of the package; Section~\siref{si:versions} lists the release behind each result and the changes between releases. The scripts that produce every figure and table are in the \code{examples} directory of the repository, and the frozen settings and order of events for the PIONEER comparisons are in the \code{PREREGISTRATION.md} files of \code{examples/validation\_pioneer\_timing} and \code{examples/validation\_pioneer\_extra} (written on 5 December 2026; their first commit, identified in Section~\siref{si:versions}, does not by itself date the earlier runs). 
Third-party data: the PIONEER Wire-arc Additive Manufacturing Open Repository (doi:10.5281/zenodo.17608626, CC BY 4.0); the current and voltage recordings of H\"olscher et al.\ (LUIS, doi:10.25835/0011019, CC BY-SA 3.0); and the NAFEMS supplementary data for the WAAM challenge problem, available from NAFEMS \cite{nafemswaam}.

\section*{CRediT authorship contribution statement}
\textbf{Achuth Chandrasekhar:} Software, Validation, Writing -- original draft. \textbf{Amir Barati Farimani:} Conceptualization, Methodology, Software, Supervision, Writing -- review \& editing.

\section*{Declaration of competing interest}
The authors declare that they have no known competing financial interests or personal relationships that could have appeared to influence the work reported in this paper.

\section*{Declaration of generative AI and AI-assisted technologies in the writing process}
During the preparation of this work the authors used Claude (Anthropic) to assist in writing parts of the software, including the solvers, the validation scripts and the tests, and in drafting and editing the text of the manuscript and the Supporting Information. All numerical results were produced by the software and the scripts in the repository, and the authors checked the results, reviewed and edited the content, and take full responsibility for the content of the publication.

\section*{Acknowledgements}
We thank the PIONEER project partners (AIMEN, Fraunhofer SCAI and EBAMS) for the open WAAM repository, the NAFEMS Manufacturing Process Simulation Working Group for the WAAM benchmark data, and L.~V.~H\"olscher, H.~J.~Maier and T.~Hassel for the arc recordings published through the LUIS repository of Leibniz Universit\"at Hannover.

\section*{Supporting Information}
Model equations and numerical methods; default parameters; material data; indicator thresholds; interfaces provided but not tested; the build-record format; verification details; case definitions; further demonstrations and the cost model; details of every comparison with experiments; and complete result tables.

\bibliographystyle{unsrtnat}
\bibliography{refs}
\end{document}